\documentclass[12pt]{article}

\usepackage{float}
\usepackage[makeroom]{cancel}
\usepackage{color}
\usepackage{graphicx}
\usepackage{amsmath}
\usepackage{amssymb}
\usepackage{xspace}
\usepackage[small]{subfigure}
\usepackage[numbers,compress]{natbib}
\usepackage[hyperfootnotes=false]{hyperref}
\usepackage{tcolorbox}

\usepackage{framed}
\usepackage{physics}
\usepackage{tensor}

\newlength{\fighskip} \fighskip=2pt
\newlength{\figvskip} \figvskip=3pt

\newcommand*{\figbox}[2]{{
  \def\figscale{#1}
  \def\arraystretch{0.8}
  \arraycolsep=0pt
  \begin{array}{c}
    \vbox{\vskip\figscale\figvskip
      \hbox{\hskip\figscale\fighskip
        \includegraphics[scale=\figscale]{#2}}}
  \end{array}}}

\usepackage{mciteplus} 
\usepackage{dcolumn}
\usepackage{bm}
\usepackage{verbatim}
\usepackage{amscd}
\usepackage{amsfonts}
\usepackage{setspace}
\usepackage{amsthm}
\usepackage{enumerate}
\usepackage{mathtools}

\theoremstyle{plain}
\newtheorem{theorem}{Theorem}
\newtheorem{lemma}[theorem]{Lemma}

\theoremstyle{definition}

\usepackage{authblk}

\title{
\vspace{-80pt}
\hfill
{\normalsize RUP-26-38}\\
\vspace{40pt}
\bf 
Resolving virtual bonds: 
Bulk reconstruction from separable measurement
}
\author[1,2]{Takato Mori\thanks{takato.mori@yukawa.kyoto-u.ac.jp}}
\author[3,4]{Beni Yoshida\thanks{byoshida@perimeterinstitute.ca}}
\affil[1]{\em \small Department of Physics, Rikkyo University, \protect\\
3-34-1 Nishi-Ikebukuro, Toshima-ku, Tokyo 171-8501, Japan}
\affil[2]{\em \small RIKEN Quantum, Transformative Research Innovation Platform of \protect\\ RIKEN platforms (TRIP) Headquarters, RIKEN, Wako 351-0198, Japan}
\affil[3]{\em \small Perimeter Institute for Theoretical Physics, Waterloo, Ontario N2L 3W8, Canada}
\affil[4]{\em \small 
Fundamental Quantum Science Program (FQSP), RIKEN, Wako 351-0198, Japan}
\date{}

\begin{document}
\maketitle

\begin{abstract}
The entanglement wedge of two boundary regions $A$ and $B$ can be strictly larger than the union of their individual entanglement wedges, $ 
\mathcal E_A\cup\mathcal E_B
\subsetneq
\mathcal E_{AB}$,
reflecting the nonlocal algebraic structure of holographic bulk reconstruction.
This raises the question of what classes of boundary operations are required to reconstruct different parts of $\mathcal E_{AB}$.
Here we study bulk reconstruction by separable measurements (SEP), a class of operations intermediate between local operations and classical communication (LOCC) and unrestricted joint operations (FULL).
We introduce a \emph{GHZ membrane} by replacing entangled virtual bonds along a bulk surface with GHZ-type bonds in random tensor networks.
We show that the virtual-bond information recorded by such a membrane can be resolved by separable measurements on $AB$ even when the membrane extends outside the individual entanglement wedges.
We develop a geometric criterion for separable reconstruction and demonstrate in vacuum AdS that the hierarchy of boundary operations,
$
{\rm LO}
\subsetneq
{\rm 1WAY\text{-}LOCC}
\subsetneq
{\rm SEP}
\subsetneq
{\rm FULL}
$ 
can be manifested as distinct bulk reconstruction regions.
From a quantum-information perspective, we show that a shared classical label encoded in products of independent random high-rank projectors can be resolved by SEP with asymptotically unit probability, whereas the optimal success probability under one-way LOCC is exponentially small.
\begin{equation}
\figbox{2.5}{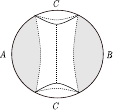} \ \subset \ \figbox{2.5}{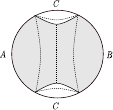} \ \subset \ 
\figbox{2.5}{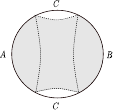} \notag
\end{equation}
\end{abstract}

\newpage

\section{Introduction}

Bulk reconstruction lies at the heart of some of the deepest questions in holography and quantum gravity, asking how local physics in an emergent spacetime is embedded in the underlying boundary quantum theory.
One of the key insights is that the bulk-to-boundary map has the structure of a quantum error-correcting code, with bulk information encoded nonlocally in the boundary degrees of freedom~\cite{Almheiri:2014lwa,Pastawski:2015qua}.
A central result in this picture is entanglement wedge reconstruction~\cite{Almheiri:2014lwa, Dong:2016eik}.
Given a boundary region $A$, the bulk operators supported inside its entanglement wedge $\mathcal E_A$, bounded by the corresponding minimal-area surface, admit representations acting only on $A$.
This connection has brought ideas from quantum information theory to the study of holography and has provided new ways to sharpen longstanding questions about the emergence of spacetime.

\begin{figure}
\centering
\includegraphics[width=0.6\textwidth]{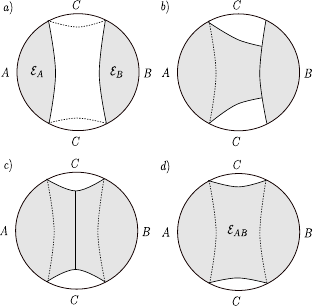}
\caption{Reconstructable regions for different classes of quantum operations. a) LO. b) 1WAY-LOCC. c) SEP. d) FULL.}
\label{fig_summary_shaded}
\end{figure}

The nonlocal nature of the bulk encoding becomes particularly manifest when the boundary is divided between two parties $A$ and $B$.
Their joint entanglement wedge can be strictly larger than the union of their individual wedges (Fig.~\ref{fig_summary_shaded}),
\begin{equation}
\mathcal E_A\cup\mathcal E_B\subsetneq\mathcal E_{AB}.
\end{equation}
This superadditivity of entanglement wedges reflects the nonlocal algebraic structure of holographic encoding.
Namely, bulk operators in $\mathcal E_A$ and $\mathcal E_B$ can be reconstructed independently by the two parties, whereas operators in the part of $\mathcal E_{AB}$ lying outside the individual wedges generally require operations involving both $A$ and $B$.
For a bulk operator $\phi$ in this region, one does not generally expect a factorized boundary representation $\phi\not\sim O_A\otimes O_B$.
Rather, a generic representation on the joint system takes the form
\begin{equation}
\phi\sim O_{AB}
=
\sum_\alpha O_{A,\alpha}\otimes O_{B,\alpha}.
\end{equation}
This leads naturally to the information-theoretic question of which classes of operations on $A$ and $B$ are sufficient to reconstruct different parts of the joint entanglement wedge.

Quantum information theory provides a hierarchy of bipartite operations between independent local operations, which we denote by LO, and unrestricted joint operations on $AB$, which we denote by FULL.
Local operations and classical communication, or LOCC, form an intermediate class between LO and FULL.
Indeed, allowing classical communication can enlarge the reconstructable bulk region beyond the individual entanglement wedges, giving an intermediate region between local reconstruction and unrestricted reconstruction on $AB$.
For instance, under one-way LOCC from $B$ to $A$, the reconstructable region is characterized by the entanglement-wedge cross section $EW(A:C)$, where $C$ denotes the complement of $AB$~\cite{MoriYoshidaConnectedWedge, Hayden:2005sqo}.

A particularly interesting class beyond LOCC is given by separable operations, or SEP.
A bipartite quantum operation $\mathcal E$ is \emph{separable} if it can be written as
\begin{equation}
\mathcal E(\rho)
=
\sum_\alpha
\left(
X_\alpha\otimes Y_\alpha
\right)
\rho
\left(
X_\alpha^\dagger\otimes Y_\alpha^\dagger
\right)
\end{equation}
where Kraus operators have factorized forms $X_\alpha\otimes Y_\alpha$.
The corresponding hierarchy of operations is
\begin{equation}
\mathrm{LO}
\subsetneq
\mathrm{LOCC}
\subsetneq
\mathrm{SEP}
\subsetneq
\mathrm{FULL}.
\end{equation}
Although every LOCC operation is separable, a separable operation need not admit an implementation by LOCC.
SEP therefore captures a form of nonlocal information processing that is strictly more powerful than LOCC without requiring fully general joint operations.
A canonical example of the separation between SEP and LOCC is provided by ``nonlocality without entanglement,'' where an orthogonal basis of product states can be perfectly distinguished by a separable measurement but not by LOCC~\cite{Bennett1999Nonlocality}.

In this work, we ask which bulk information can be reconstructed by separable operations.
Our proposal is based on a new membrane-like object that we call a \emph{GHZ membrane}, which coherently records the entanglement that glues the two sides of a bulk cut (see Refs.~\cite{SusskindGHZ,Jiang:2025iet,JiangLiuBookletWormholes} for discussions of GHZ states in gravity).
We study this proposal in random tensor networks (RTNs), where a GHZ membrane is realized by promoting the entangled bonds across the cut to GHZ-type bonds that record their virtual labels.
Remarkably, these virtual-bond degrees of freedom can in some cases be resolved by a separable measurement on $AB$ even though they are inaccessible to either boundary region individually.
Once resolved, the remaining tensor network changes accordingly and additional bulk degrees of freedom can become locally reconstructable.

We first demonstrate this mechanism in the simplest Haar-random tensor networks.
For a single tensor, reconstruction from a smaller boundary subsystem fails, while for two tensors we show rigorously that the shared virtual bond can be resolved with asymptotically unit probability by a separable measurement despite being inaccessible from either subsystem separately.
We then extend the analysis to general RTNs and develop an entropic criterion for determining when a GHZ membrane can be resolved.
The resulting reconstructable region contains those accessible by local and one-way LOCC reconstruction and can extend strictly beyond them, realizing in the bulk the hierarchy of allowed boundary operations.

Our results are also of independent interest from a quantum information perspective.
The simplest setting that exhibits nontrivial virtual-bond resolution consists of two Haar-random tensors connected by a shared virtual bond.
This two-tensor problem can be viewed as a random state-discrimination problem for the ensemble
\begin{equation}
\rho_{AB}^{(i)}
\simeq
\frac{1}{c_Ac_B}
\Pi_{A,i}\otimes\Pi_{B,i},
\end{equation}
where $\Pi_{A,i}$ and $\Pi_{B,i}$ are independent random projectors of ranks $c_A$ and $c_B$, while the same classical label $i$ is shared between the two subsystems.
The rank-one version of the closely related random product projector problem was studied by Ambainis, Harrow, and Hastings~\cite{AmbainisHarrowHastings2012}, who analyzed the operator norm of sums of random product states.
Our main technical result for the two-tensor network extends this problem to products of random higher-rank projectors and shows that, in an appropriate regime, the shared label can be resolved asymptotically by separable measurements.
At the same time, we show that such resolution is obstructed under one-way LOCC.
The two-tensor construction therefore provides a random high-dimensional state-discrimination setting exhibiting a separation between separable and one-way-LOCC measurements (Sec.~\ref{sec:1WAY-LOCC}).

The remainder of this paper is organized as follows.
In Sec.~\ref{sec:separable-reconstruction}, we illustrate the mechanism of separable reconstruction in simple Haar-random tensor networks and establish a separation between separable measurements and one-way LOCC.
In Sec.~\ref{sec:sep-example}, we examine the role of basis dependence in virtual-bond resolution through the example of nonlocality without entanglement.
In Sec.~\ref{sec:GHZ-membranes-RTN}, we generalize the construction to random tensor networks by introducing GHZ membranes and formulate a geometric criterion for separable reconstruction.
In Sec.~\ref{sec:vacuum-AdS3}, we apply this criterion to vacuum AdS$_3$ and compare the resulting reconstruction regions with those associated with one-way LOCC and the minimal tripartition surface.
In Sec.~\ref{sec:outlook}, we summarize our results and discuss future directions.
Appendix~\ref{sec:proofs} provides the technical proofs of our results on random product projectors and the obstruction to one-way LOCC.
Appendix~\ref{app:bipartite-dephasing} presents an equivalent characterization of the separable reconstruction region in terms of bipartite dephasing.
Appendix~\ref{app:AdS3-reconstruction} collects the detailed geometric calculations underlying the reconstruction regions in vacuum AdS$_3$.

\section{Reconstruction by separable operations}
\label{sec:separable-reconstruction}

We begin by illustrating the basic mechanism of separable reconstruction in the simplest Haar-random tensor networks.

A single random tensor exhibits the familiar obstruction to reconstruction outside the entanglement wedge.
The situation changes dramatically when two random tensors are connected by a shared virtual bond.
Although the information carried by this bond cannot be accessed from either boundary subsystem separately, we show that it can be \emph{resolved} by a separable measurement.
Conditioning on the measurement outcome then changes the effective entanglement structure, making additional degrees of freedom locally accessible.

\subsection{One tensor}
\label{subsec:one-tensor}

Consider a tripartite Haar-random pure state 
\begin{equation}
|\Psi\rangle_{ABC} = \figbox{2.0}{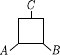},
\end{equation}
and write
\begin{equation}
a=2^A,
\qquad
b=2^B,
\qquad
c=2^C.
\end{equation}
We assume the local triangle inequalities
\begin{equation}
A<B+C,
\qquad
B<C+A,
\qquad
C<A+B.
\end{equation}
Otherwise, two smaller subsystems will be maximally entangled with the largest one, and the reconstruction problem would be trivial.
Choosing a basis $\{|i\rangle_C\}_{i=1}^c$, we can decompose the state as
\begin{equation}
|\Psi\rangle_{ABC}
=
\sum_{i=1}^c
\sqrt{p_i}\,
|\psi_i\rangle_{AB}|i\rangle_C.
\label{eq:1TN-decomposition}
\end{equation}
For a Haar-random state, the probabilities $p_i$ are sharply concentrated around $1/c$, while the normalized states $|\psi_i\rangle_{AB}$ are independently Haar distributed at leading order.
Approximating $p_i \simeq 1/c$ does not affect our argument crucially. One may consider this problem as distinguishing classical labels by considering a random isometry from $C$ to $AB$.

The label $i$ is readily accessible from the full system $AB$ as $|\psi_i\rangle_{AB}$ are nearly orthogonal to each other.
The nontrivial question is whether the same information can be resolved from $A$ alone.
After tracing out $B$, the label $i$ is encoded in the conditional state
\begin{equation}
\rho_A^{(i)}
=
\Tr_B|\psi_i\rangle\langle\psi_i|
\end{equation}
which occurs with almost uniform probability $\approx 1/c$.
Furthermore, for a Haar-random state, $\rho_A^{(i)}$ is approximately maximally mixed on a random subspace of dimension
\begin{equation}
m:=\min\{a,b\}.
\end{equation}
Denoting the corresponding support projector by $\Pi_i$, we therefore have, at leading order,
\begin{equation}
\rank\Pi_i=m,
\qquad
\rho_A^{(i)}
\simeq
\frac{1}{m}\Pi_i.
\label{eq:1TN-flatness}
\end{equation}
Thus, determining $i$ from $A$ reduces to distinguishing a collection of random $m$-dimensional subspaces $\{\Pi_i\}$ of $\mathcal H_A$:
\begin{align}
\Pi_i \stackrel{?}{\rightarrow} i . 
\end{align}

Before constructing a candidate measurement protocol, it is useful to estimate how densely these random subspaces occupy $\mathcal H_A$.
There are $c$ candidate subspaces ${\Pi_i}$, each of dimension $m$, inside a Hilbert space of dimension $a$.
Their occupation ratio is therefore
\begin{equation}
\frac{cm}{a}.
\label{eq:1TN-occupation}
\end{equation}
If this ratio were much smaller than one, the random subspaces would be nearly orthogonal and the label $i$ could be distinguished easily.
In the present regime, however, the occupation ratio is parametrically large $\frac{cm}{a}\gg 1$.
The candidate subspaces therefore strongly overfill $\mathcal H_A$.
Although the overlap between any particular pair of random subspaces may be small, the cumulative overlap among the $c$ candidates is large.

Let us make this intuition more precise.
If these subspaces were mutually orthogonal, the support projectors $\Pi_i$ themselves would define a measurement that identifies the label $i$.
For random subspaces, however, different supports have small but nonzero overlaps.
Consequently, the sum
\begin{equation}
S:=\sum_{i=1}^c\Pi_i
\end{equation}
need not satisfy $S\leq I_A$, and the collection $\{\Pi_i\}$ does not in general define a valid POVM.

A natural way to obtain a proper measurement is to rescale all the support projectors by a common factor,
\begin{equation}
M_i:=t\Pi_i,
\qquad
t:=\frac{1}{\|S\|_{\rm op}},
\end{equation}
where $\|S\|_{\rm op}$ denotes the largest eigenvalue of the positive operator $S$.
With this choice, $tS\leq I_A$, and the remaining operator $M_{\rm fail}:=I_A-tS$ is positive, so that $\{M_i,M_{\rm fail}\}$ defines a valid POVM.
Since $\rho_A^{(i)}$ is supported on $\Pi_i$, the probability of correctly identifying the label is
\begin{equation}
\Tr\left(M_i\rho_A^{(i)}\right)\simeq t.
\end{equation}
The reconstruction problem therefore reduces to estimating the largest eigenvalue of the sum of random support projectors.

Haar invariance gives
\begin{equation}
\mathbb E\,\Pi_i
=
\frac{m}{a}I_A,
\qquad
\mathbb E\,S
=
\frac{cm}{a}I_A.
\label{eq:one-tensor-S-mean}
\end{equation}
In fact, a standard matrix-concentration estimate shows that the spectrum of $S$ is sharply concentrated around its mean, giving
\begin{equation}
\|S\|_{\rm op}
\simeq
\frac{cm}{a},
\qquad
t\simeq
\frac{a}{cm}
\end{equation}
as shown in appendix~\ref{sec:Chernoff}.
Hence, for an approximately uniform distribution of the labels, the probability of successfully distinguishing the label is parametrically small:
\begin{equation}
P_{\rm succ}
\simeq
\frac{a}{cm}
\ll1.
\label{eq:1TN-success}
\end{equation}

This obstruction has a simple interpretation from entanglement-wedge reconstruction.
In the regime above, the RT surface associated with $A$ cuts the $A$ leg itself, and the degrees of freedom on $C$ lie outside the entanglement wedge of $A$: 
\begin{align}
\figbox{2.0}{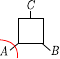},
\end{align}
For Haar-random states, this obstruction is not specific to the support-projector measurement.
The information carried by $C$ cannot be reconstructed from $A$ with nonvanishing accuracy by an arbitrary measurement.
The one-tensor example will serve as the local obstruction against which we compare the two-tensor problem.

\subsection{Two tensors and the shared virtual bond}
\label{subsec:two-tensor}

We now consider two independent Haar-random tensors 
\begin{align}
|G\rangle_{A C_A R} &=  \figbox{2.0}{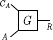} \
\simeq
\frac{1}{\sqrt r}
\sum_{i=1}^r
|\psi_i\rangle_{A C_A}|i\rangle_R \\
|H\rangle_{B C_B R'} &=  \figbox{2.0}{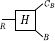} \
\simeq
\frac{1}{\sqrt r}
\sum_{i=1}^r
|\phi_i\rangle_{B C_B}|i\rangle_{R'}.
\label{eq:2TN-tensors}
\end{align}
Contracting the $R$ and $R'$ legs gives the two-tensor network state 
\begin{equation}
|\Psi\rangle_{A C_A B C_B} =  \ \sqrt{r} \figbox{2.0}{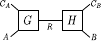} \
\simeq 
\frac{1}{\sqrt r}
\sum_{i=1}^r
|\psi_i\rangle_{A C_A}
|\phi_i\rangle_{B C_B}. 
\label{eq:2TN-contracted-state}
\end{equation}
We write
\begin{equation}
a=2^A,
\qquad
b=2^B,
\qquad
c_A=2^{C_A},
\qquad
c_B=2^{C_B},
\qquad
r=2^R.
\end{equation}
For each tensor, we assume the local triangle inequalities
\begin{equation}
A<C_A+R,
\qquad
C_A<A+R,
\qquad
R<A+C_A,
\end{equation}
and
\begin{equation}
B<C_B+R,
\qquad
C_B<B+R,
\qquad
R<B+C_B.
\end{equation}
In addition, we focus on the regime
\begin{equation}
R+C_A+C_B<A+B
\label{eq:2TN-global-condition}
\end{equation}
which will turn out to ensure separable reconstruction.
Combining Eq.~\eqref{eq:2TN-global-condition} with the local triangle inequalities also gives
\begin{equation}
A>C_A,
\qquad
B>C_B.
\label{eq:2TN-local-after-resolution}
\end{equation}

We now ask whether the degrees of freedom on $C_A$ and $C_B$ can be reconstructed from the boundary subsystems $A$ and $B$.
While independent local reconstruction is impossible, $C_A$ and $C_B$ can be reconstructed from $A$ and $B$ using separable measurements.
The key idea is to first ``resolve'' the quantum information carried by the internal bond connecting the two tensors $G$ and $H$.
The two tensors are tied together through the entanglement across this bond, and the corresponding information is encoded jointly in $A$ and $B$ even though it is inaccessible to either subsystem separately.
Once the virtual bond is measured, $C_A$ and $C_B$ become locally reconstructable from $A$ and $B$, respectively.

To make this idea concrete, choose a basis $\{|i\rangle\}_{i=1}^r$ for the virtual bond and write the physical state as
\begin{equation}
|\Psi\rangle_{A C_A B C_B}
\simeq \frac{1}{\sqrt{r}}
\sum_{i=1}^r
|\psi_i\rangle_{A C_A}
|\phi_i\rangle_{B C_B}.
\label{eq:2TN-contracted-state2}
\end{equation}
The virtual label $i$ identifies a correlated sector of the two tensors.
If one has access to the full system $A C_A B C_B$, this label can be distinguished with asymptotically unit probability.
Indeed, for different values of $i$, the states
\begin{equation}
|\psi_i\rangle_{A C_A}
|\phi_i\rangle_{B C_B}
\end{equation}
are approximately mutually orthogonal, and hence can be distinguished by a projective measurement.

The nontrivial question is whether the same information can be measured using only the physical subsystems $A$ and $B$.
After tracing out $C_A C_B$, the state conditioned on the virtual label $i$ is
\begin{equation}
\rho_{AB}^{(i)}
=
\rho_A^{(i)}
\otimes
\rho_B^{(i)},
\end{equation}
where
\begin{equation}
\rho_A^{(i)}
=
\Tr_{C_A}|\psi_i\rangle\langle\psi_i|,
\qquad
\rho_B^{(i)}
=
\Tr_{C_B}|\phi_i\rangle\langle\phi_i|.
\end{equation}
Resolving the virtual bond therefore amounts to distinguishing the ensemble $\{\rho_{AB}^{(i)}\}$ and identifying the value of $i$ from measurements on $AB$.

We can also give a direct physical meaning to the virtual-bond label $i$.
To make this explicit, introduce a reference system $\bar R$ that coherently records the label, 
\begin{equation}
|\widetilde\Psi\rangle_{A C_A B C_B\bar R}
=
\frac{1}{\sqrt{r}}\figbox{2.0}{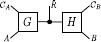} \
\simeq
\frac{1}{\sqrt r}
\sum_{i=1}^r
|\psi_i\rangle_{A C_A}
|\phi_i\rangle_{B C_B}
|i\rangle_{\bar R}.
\label{eq:2TN-reference-state}
\end{equation}
In the tensor network picture, this amounts to replacing the EPR contraction on $RR'$ by a GHZ state,
\begin{equation}
|\mathrm{GHZ}\rangle_{RR'\bar R}
=
\frac{1}{\sqrt r}
\sum_{i=1}^r
|i\rangle_R|i\rangle_{R'}|i\rangle_{\bar R} \ = \ \frac{1}{\sqrt{r}}\figbox{2.0}{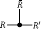}.
\label{eq:2TN-GHZ}
\end{equation}
The reference system $\bar R$ therefore provides a physical record of the virtual-bond label.
In this purified picture, resolving the label $i$ amounts to asking whether the information stored in $\bar R$ can be recovered from $AB$.

\subsection{Separable reconstruction of the virtual bond}
\label{subsec:2TN-separable}

We now ask whether the virtual label $i$ can be resolved from the conditional states $\rho_{AB}^{(i)}= \rho_A^{(i)}
\otimes
\rho_B^{(i)}$.
Denote their support projectors by
\begin{equation}
\Pi_{A,i}
:=
\operatorname{supp}\rho_A^{(i)},
\qquad
\Pi_{B,i}
:=
\operatorname{supp}\rho_B^{(i)},
\qquad
\Pi_i
:=
\Pi_{A,i}\otimes\Pi_{B,i}.
\end{equation}
Since $A>C_A$ and $B>C_B$, the local supports have dimensions $c_A$ and $c_B$, while the product support $\Pi_i$ has dimension $c_Ac_B$.
The problem of resolving $i$ can therefore be viewed as distinguishing the corresponding random product subspaces $\{\Pi_i\}$:
\begin{align}
\Pi_{A,i}\otimes\Pi_{B,i} \stackrel{?}{\rightarrow} i. 
\end{align}

From either subsystem alone, the label cannot be resolved because the families $\{\Pi_{A,i}\}$ and $\{\Pi_{B,i}\}$ are strongly overcrowded inside $\mathcal H_A$ and $\mathcal H_B$, exactly as in the one-tensor problem.
The product supports $\{\Pi_i\}$ behave very differently.
There are $r$ such subspaces, each of dimension $c_Ac_B$, inside the joint Hilbert space of dimension $ab$.
Their occupation ratio is
\begin{equation}
\lambda_{\rm 2TN}
:=
\frac{r c_Ac_B}{ab}
=
2^{R+C_A+C_B-A-B}.
\label{eq:lambda-2TN}
\end{equation}
By Eq.~\eqref{eq:2TN-global-condition},
\begin{equation}
\lambda_{\rm 2TN}\ll1.
\end{equation}
Thus the supports are overcrowded when viewed from either $A$ or $B$ separately, while the product subspaces are sparse inside $\mathcal H_A\otimes\mathcal H_B$.
This is the basic reason why the virtual label can be resolved by a separable measurement.

To construct a separable measurement protocol, define
\begin{equation}
S
:=
\sum_{i=1}^r
\Pi_{A,i}\otimes\Pi_{B,i},
\qquad
M_i
:=
t\,\Pi_{A,i}\otimes\Pi_{B,i},
\qquad
t
:=
\frac{1}{\|S\|_{\rm op}}.\label{eq:2TN-measurement}
\end{equation}
Here $\|S\|_{\rm op}$ denotes the operator norm of $S$, which is equal to its largest eigenvalue since $S$ is positive semidefinite.
Each $M_i$ is a product operator and hence separable across $A:B$.\footnote{
Throughout this paper, we call a family of measurement operators $\{M_j\}$ SEP if each $M_j$ is separable across $A:B$ and $\sum_j M_j\leq I_{AB}$.
These conditions do not guarantee that the failure operator $I_{AB}-\sum_j M_j$ is separable.
A similar convention was employed in Ref.~\cite{AmbainisHarrowHastings2012} under the name of separable-once-removed measurements.
Such measurements can still be implemented by separability-preserving operations if the post-measurement state is discarded upon failure.
For our reconstruction problem, it is natural to adopt this more general definition since we are concerned with the successful measurement outcomes, and the failure probability is asymptotically vanishing.
}

The sparse occupation ratio already gives a simple random-matrix estimate for $\|S\|_{\rm op}$.
We have
\begin{equation}
\Tr S
=
rc_Ac_B,
\end{equation}
while the overlap between two distinct random product supports is typically
\begin{equation}
\mathbb E\Tr(\Pi_i\Pi_j)
\simeq
\frac{(c_Ac_B)^2}{ab}.
\end{equation}
It follows that
\begin{equation}
\frac{1}{rc_Ac_B}\,
\mathbb E\Tr S^2
=
1+O(\lambda_{\rm 2TN}).
\end{equation}
Thus the nonzero eigenvalues of $S$ have mean close to one and variance of order $\lambda_{\rm 2TN}$.
Standard random-matrix intuition then suggests the following estimate:
\begin{equation}
\|S\|_{\rm op}
\simeq
1+O\left(\lambda_{\rm 2TN}^{1/2}\right)
\label{eq:2TN-random-matrix-estimate}
\end{equation}
where the random product supports become asymptotically orthogonal as $\lambda_{\rm 2TN}\rightarrow0$.

For completeness, the following lemma gives a direct concentration estimate establishing this behavior with a slightly weaker exponent than Eq.~\eqref{eq:2TN-random-matrix-estimate}.

\begin{lemma}[Random product projectors]
\label{lem:random-product-projectors}
Consider
\begin{equation}
S
=
\sum_{i=1}^r
\Pi_{A,i}\otimes\Pi_{B,i},
\end{equation}
where $\Pi_{A,i}$ and $\Pi_{B,i}$ are the random support projectors defined above.
Suppose that the logarithmic dimensions $A,B,R,C_A,C_B$ satisfy the dimension inequalities above with $\Omega(n)$ gaps.
Then, except with probability doubly exponentially small in $n$,
\begin{equation}
\|S\|_{\rm op}
\leq
1+O\left(\lambda_{\rm 2TN}^{1/4}\right).
\label{eq:2TN-main-operator-norm}
\end{equation}
\end{lemma}

The proof is given in Appendix~\ref{app:2TN-proof}.
Since $S$ contains projectors as positive summands, $\|S\|_{\rm op}\geq1$, and hence
\begin{equation}
\|S\|_{\rm op}
=
1+O\left(\lambda_{\rm 2TN}^{1/4}\right),
\qquad
t
=
1-O\left(\lambda_{\rm 2TN}^{1/4}\right).
\end{equation}
The virtual-bond label can consequently be resolved with asymptotically unit success probability,
\begin{equation}
P_{\rm succ}(I|A:B)
=
1-O\left(\lambda_{\rm 2TN}^{1/4}\right).
\label{eq:2TN-SEP-success}
\end{equation}
Here $P_{\rm succ}(I|A:B)$ denotes the average probability of correctly identifying the virtual-bond label $i$ by the above measurement on $AB$.
Thus, although the label $i$ is inaccessible from either subsystem individually, it can be resolved by a separable measurement on the joint system $A:B$.

\subsection{Separable reconstruction}

One striking consequence of the separable measurement is that, once the virtual-bond label $i$ has been measured, the remaining degrees of freedom $C_A$ and $C_B$ become locally reconstructable from $A$ and $B$, respectively.
Fixing the label $i$ effectively removes the shared $R$ bond, 
\begin{align}
\Pi_{A,i}\otimes\Pi_{B,i} \ \rightarrow \ \figbox{2.2}{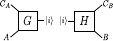}
\end{align}
and leaves two independent Haar-random bipartite states $|\psi_i\rangle_{A C_A}$ and $|\phi_i\rangle_{B C_B}$.
Since Eq.~\eqref{eq:2TN-local-after-resolution} gives $C_A<A$ and $C_B<B$, the remaining degrees of freedom can be reconstructed locally.

This should be contrasted with the situation before the shared bond is measured.
The local triangle inequalities imply that $C_A$ lies outside the entanglement wedge of $A$, and similarly $C_B$ lies outside that of $B$.
Measuring the virtual bond by a separable operation fixes the shared degree of freedom and changes the effective entanglement structure, after which $C_A$ and $C_B$ become accessible to local reconstruction.
Thus the separable measurement does not merely reveal the virtual-bond label itself. 
It also unlocks bulk information that was inaccessible to either boundary subsystem.

\subsection{Obstruction to one-way LOCC}
\label{sec:1WAY-LOCC}

So far, we have shown that separable measurements can resolve virtual-bond information that is inaccessible from either $A$ or $B$ separately, and thereby enlarge the reconstructable bulk region.
We now ask whether the virtual-bond label can be resolved by allowing classical communication between $A$ and $B$.

In Appendix~\ref{app:1WAY-LOCC}, we show that the optimal success probability under one-way LOCC in either direction is bounded by
\begin{equation}
P_{\rm succ}^{\rm 1WAY}
\leq
K\left(
\frac{a}{rc_A}
+
\frac{b}{rc_B}
\right),
\end{equation}
where $K$ is a positive constant independent of the subsystem dimensions.
Under the dimension inequalities assumed above, both terms on the right-hand side are exponentially small in $n$.
This should be contrasted with the success probability of the separable measurement constructed in Sec.~2.3,
\begin{equation}
P_{\rm succ}^{\rm 1WAY}
=
2^{-\Omega(n)},
\qquad
P_{\rm succ}^{\rm SEP}
=
1-o(1).
\end{equation}
Thus, the two-tensor network exhibits an asymptotic separation between one-way LOCC and SEP.
Whether this separation persists under unrestricted two-way LOCC remains an open question.
\subsection{Entanglement-wedge interpretation}
\label{subsec:2TN-entropic}

The argument above establishes directly that the virtual-bond label can be resolved by a separable measurement.
There is also a simpler way to understand why the information carried by the virtual bond should be reconstructable from $AB$.

Consider the GHZ-purified state in Eq.~\eqref{eq:2TN-reference-state}, where the reference system $\bar R$ records the virtual-bond label.
From the viewpoint of entanglement-wedge reconstruction, we may regard $\bar R$ as an additional degree of freedom and ask whether it lies inside the entanglement wedge of $AB$.
In the regime
\begin{equation}
A+B>R+C_A+C_B,
\end{equation}
the minimal surface associated with $AB$ cuts the three systems $\bar R$, $C_A$, and $C_B$ rather than $A$ and $B$ themselves:
\begin{align}
\figbox{2.0}{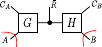} \ > \  \figbox{2.0}{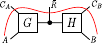}\ .
\end{align}
Thus $\bar R$ lies inside the entanglement wedge of $AB$, suggesting that the virtual-bond information can be reconstructed from the joint boundary system.

The same conclusion follows directly from the entanglement entropies.
At leading order,
\begin{equation}
S_{AB}
=
R+C_A+C_B,
\qquad
S_{\bar R}
=
R,
\qquad
S_{AB\bar R}
=
C_A+C_B.
\end{equation}
Consequently,
\begin{equation}
I(AB:\bar R)
=
S_{AB}+S_{\bar R}-S_{AB\bar R}
=
2R.
\label{eq:2TN-mutual-information}
\end{equation}
Since $2R$ is the maximal possible mutual information between $\bar R$ and any other system, the reference system is nearly maximally entangled with degrees of freedom encoded in $AB$.
This provides a simple entropic explanation for why the virtual-bond label can be resolved from the joint subsystem $AB$.

This argument, however, only establishes reconstruction by an unrestricted operation on $AB$.
It does not by itself imply that the reconstruction can be implemented by a separable measurement.
The product structure of the conditional states,
\begin{equation}
\rho_{AB}^{(i)}
=
\rho_A^{(i)}\otimes\rho_B^{(i)},
\end{equation}
naturally suggests the separable projectors $\Pi_{A,i}\otimes\Pi_{B,i}$.
Whether these operators can be normalized into a successful measurement is a stronger question, answered by the operator-norm estimate in Sec.~\ref{subsec:2TN-separable}.


\section{Basis (in)dependence of separable reconstruction}
\label{sec:sep-example}

The fact that separable measurements can distinguish states that cannot be distinguished by LOCC has been known since the work of Bennett \emph{et al.} on nonlocality without entanglement~\cite{Bennett1999Nonlocality}.
Here, we revisit their construction from the perspective of virtual-bond reconstruction.

Consider two qutrits with orthonormal basis $\{|0\rangle,|1\rangle,|2\rangle\}$ and define
\begin{equation}
|0\pm1\rangle
:=
\frac{|0\rangle\pm|1\rangle}{\sqrt{2}},
\qquad
|1\pm2\rangle
:=
\frac{|1\rangle\pm|2\rangle}{\sqrt{2}}.
\end{equation}
The following nine states form a complete orthonormal product basis of $\mathbb C^3\otimes\mathbb C^3$,
\begin{equation}
\begin{split}
&|1\rangle|1\rangle,\\
&|0\rangle|0+1\rangle,\qquad |0\rangle|0-1\rangle,\\
&|2\rangle|1+2\rangle,\qquad |2\rangle|1-2\rangle,\\
&|0+1\rangle|2\rangle,\qquad |0-1\rangle|2\rangle,\\
&|1+2\rangle|0\rangle,\qquad |1-2\rangle|0\rangle.
\end{split}
\label{eq:domino-states}
\end{equation}

Since every state in Eq.~\eqref{eq:domino-states} is a product state, the projective measurement onto this basis,
\begin{equation}
M_i
=
|\psi_i\rangle\langle\psi_i|,
\qquad
\sum_{i=1}^9M_i=I,
\end{equation}
is a separable measurement and distinguishes the nine states perfectly.
It is nevertheless impossible to distinguish these states perfectly by LOCC.

The difficulty is already visible from the fact that the states seen by either party are not mutually orthogonal.
For example, Alice encounters states such as $|0\rangle$, $|0\pm1\rangle$, and $|1\pm2\rangle$, which cannot all be distinguished by a single local measurement.
The orthogonality of the global states is instead distributed between the two parties, so that different pairs are distinguished on different subsystems.
Bennett \emph{et al.} showed that these nine product states cannot be perfectly distinguished by any LOCC protocol~\cite{Bennett1999Nonlocality}.

The same basic mechanism appears in our virtual-bond reconstruction for the Haar-random two-tensor network.
The states associated with different virtual labels have substantial overlap when viewed from either boundary subsystem separately, but their global product states become nearly orthogonal on the joint system.
A separable measurement can exploit this joint product structure and resolve information that is inaccessible locally.

To compare the two constructions, let us represent the above nine product states as a two-tensor network.
Writing
\begin{equation}
|\psi_i\rangle_{AB}
=
|\alpha_i\rangle_A|\beta_i\rangle_B,
\end{equation}
we introduce two tensors $T_A$ and $T_B$ defined by
\begin{equation}
T_A |i\rangle=|\alpha_i\rangle_A,
\qquad
T_B|i\rangle=|\beta_i\rangle_B,
\end{equation}
where the input legs of both tensors have dimension nine.
Contracting these tensors along their input legs with a maximally entangled state gives
\begin{equation}
|\Psi\rangle_{AB}
=
\frac{1}{3}\sum_{i=1}^9
|\alpha_i\rangle_A|\beta_i\rangle_B = \ \figbox{2.0}{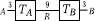} .
\end{equation}
As in our two-tensor network, we replace the maximally entangled state on the virtual bond with a GHZ state to obtain
\begin{equation}
|\widetilde\Psi\rangle_{AB\bar R}
=
\frac{1}{3}\sum_{i=1}^9
|\alpha_i\rangle_A|\beta_i\rangle_B|i\rangle_{\bar R} = \ \figbox{2.0}{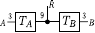}.
\end{equation}
The virtual-bond label $i$ can then be resolved perfectly by SEP, but not by LOCC.

There is, however, an important difference between the two constructions. 
In the Haar-random two-tensor network, the reconstruction of virtual-bond labels does not depend on the choice of Schmidt basis on the virtual bond.
Due to Haar invariance, the reconstruction result holds with high probability for any fixed choice of basis.

In the above construction, on the other hand, the choice of basis on the virtual bond is important.
Consider another Schmidt basis obtained by a unitary transformation,
\begin{equation}
|u_i\rangle=\sum_{j=1}^9 U_{ji}|j\rangle.
\end{equation}
Replacing the maximally entangled state with a GHZ state in this basis gives
\begin{equation}
|\widetilde\Psi^{(U)}\rangle_{AB\bar R}
\propto
\sum_{i=1}^9
T_A|u_i\rangle\otimes T_B|u_i^*\rangle\otimes|i\rangle_{\bar R}.
\end{equation}
While the states associated with different virtual-bond labels remain product states, they are no longer orthogonal for a generic choice of $U$.
Hence the virtual-bond label cannot be resolved perfectly in a generic basis, even by a joint measurement on $AB$.

\section{GHZ membranes in random tensor networks}
\label{sec:GHZ-membranes-RTN}

The two-tensor example demonstrates that information carried by an internal bond can be resolved by a separable measurement and that measuring this information can enlarge the locally reconstructable region.
We now extend this construction to general random tensor networks~\cite{Hayden:2016cfa}.

\subsection{GHZ membranes}
\label{subsec:GHZ-membranes}

\begin{figure}
\centering
\includegraphics[width=0.4\textwidth]{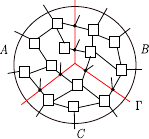}
\caption{A random tensor network state with a GHZ membrane placed on the tripartition surface $\Gamma$.}
\label{fig_Haar_RTN}
\end{figure}

Consider a random tensor network state $|\Psi\rangle_{ABC}$ with a boundary tripartition $A:B:C$.
Let
\begin{equation}
\Gamma
=
\Gamma_{AB}
\cup
\Gamma_{BC}
\cup
\Gamma_{CA}
\end{equation}
be a bulk tripartition surface dividing the tensor network into regions $V_A$, $V_B$, and $V_C$, homologous to each boundary subsystems (Fig.~\ref{fig_Haar_RTN}).
Here $\Gamma_{XY}$ denotes the interface between the bulk regions $V_X$ and $V_Y$.
An ordinary tensor-network bond $e$ of dimension $D_e$ is represented by EPR pairs $|\mathrm{EPR}\rangle_{ee'}
=
\frac{1}{\sqrt{D_e}}
\sum_{i=1}^{D_e}
|i,i\rangle_{ee'}$. 
To place a GHZ membrane on $\Gamma$, we replace every bond $e\in\Gamma$ by
\begin{equation}
|\mathrm{GHZ}\rangle_{ee'\bar e}
=
\frac{1}{\sqrt{D_e}}
\sum_{i=1}^{D_e}
|i,i\rangle_{ee'}
|i\rangle_{\bar e}.
\label{eq:general-GHZ-edge}
\end{equation}
Here $e$ and $e'$ denote the two virtual subsystems associated with the bond, and $\bar e$ is a reference system that records the virtual-bond label $i$.
A related construction that promotes virtual-bond indices to physical bulk degrees of freedom was studied in the context of lifted tensor networks~\cite{McMahonSinghBrennen2020}.

We denote the resulting pure state by
\begin{equation}
|\Phi^\Gamma\rangle_{ABC\Gamma},
\label{eq:general-GHZ-state}
\end{equation}
where $\Gamma$ denotes the collection of reference systems on the membrane.
Tracing out these reference systems dephases the bonds on $\Gamma$,
\begin{equation}
\sigma^\Gamma_{ABC}
:=
\Tr_\Gamma
|\Phi^\Gamma\rangle\langle\Phi^\Gamma|.
\end{equation}

\subsection{Replica calculation}
\label{subsec:GHZ-replica}

To determine when the information recorded by the GHZ membrane can be reconstructed from $AB$, we first ask how much of the membrane record is encoded in the reduced state on $AB$.
A useful diagnostic is the second R\'enyi entropy of $AB$ in the GHZ-purified state.

The corresponding replica calculation was developed in our previous work on the relative entropy of entanglement~\cite{MoriYoshidaREE, MoriYoshidaREETripartite}, where the effect of bond dephasing was shown to reduce to an Ising--OR model.
Here we briefly review the construction in the notation appropriate to the present reconstruction problem.

Defining
\begin{equation}
\sigma^\Gamma_{AB}
:=
\Tr_{C\Gamma}
|\Phi^\Gamma\rangle\langle\Phi^\Gamma|,
\end{equation}
we consider
\begin{equation}
S_{AB}^{(2)}
\bigl(
\sigma^\Gamma_{AB}
\bigr)
:=
-\log_2
\Tr
\left[
\left(
\sigma^\Gamma_{AB}
\right)^2
\right].
\label{eq:general-Gamma-Renyi}
\end{equation}
For the second R\'enyi entropy, the Haar average assigns a replica permutation
\begin{equation}
g_v\in S_2=\{e,\tau\}
\end{equation}
to every bulk tensor $v$.
Here $e$ is the identity and $\tau$ exchanges the two replicas.
It is convenient to introduce an Ising variable
\begin{equation}
s_v
=
\begin{cases}
0,
&g_v=e,
\\[1mm]
1,
&g_v=\tau.
\end{cases}
\end{equation}
The boundary conditions are
\begin{equation}
s=1
\quad\text{on }A,B,
\qquad
s=0
\quad\text{on }C.
\label{eq:general-Gamma-boundary-condition}
\end{equation}

For an edge $e$ of dimension $D_e$, we write
\begin{equation}
\ell_e
:=
\log_2D_e.
\end{equation}
For an ordinary EPR edge $e=(uv)$ not contained in $\Gamma$, the normalized replica weight is
\begin{equation}
W_e(s_u,s_v)
=
D_e^{-|s_u-s_v|}.
\end{equation}
Its contribution to the replica action is therefore
\begin{equation}
-\log_2W_e(s_u,s_v)
=
\ell_e|s_u-s_v|.
\label{eq:general-ordinary-edge-cost}
\end{equation}

For an edge $e\in\Gamma$, the third leg of the GHZ state belongs to the reference system and carries the identity permutation.
The corresponding normalized weight is
\begin{equation}
W_e^\Gamma(s_u,s_v)
=
\begin{cases}
1,
&s_u=s_v=0,
\\[1mm]
D_e^{-1},
&\text{otherwise}.
\end{cases}
\label{eq:general-GHZ-edge-weight}
\end{equation}
Equivalently,
\begin{equation}
-\log_2W_e^\Gamma(s_u,s_v)
=
\ell_e\max\{s_u,s_v\}.
\label{eq:general-GHZ-OR-cost}
\end{equation}
An edge on the GHZ membrane therefore contributes whenever at least one of its adjacent spins is equal to one.
Unlike an ordinary EPR edge, it also contributes when both adjacent spins are equal to one.

\begin{figure}
\centering
\includegraphics[width=0.55\textwidth]{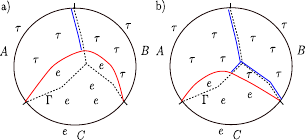}
\caption{Examples of replica configurations in the Ising--OR model.
The ordinary Ising domain walls are shown in red, the tripartition surface $\Gamma$ is indicated by the dotted lines, and the portions of $\Gamma$ contributing through the OR interaction are shown in blue.
}
\label{fig:Ising-OR}
\end{figure}

Combining the two types of edges gives the Ising--OR action
\begin{equation}
F_\Gamma[s]
:=
\sum_{e=(uv)\notin\Gamma}
\ell_e|s_u-s_v|
+
\sum_{e=(uv)\in\Gamma}
\ell_e\max\{s_u,s_v\}.
\label{eq:general-Ising-OR-action}
\end{equation}
The first term is the usual Ising domain-wall energy, while the second is the OR interaction induced by the GHZ membrane.
The two contributions are illustrated in Fig.~\ref{fig:Ising-OR}.

At leading order in the large bond dimensions,
\begin{equation}
\mathbb E
\Tr
\left[
\left(
\sigma^\Gamma_{AB}
\right)^2
\right]
\simeq
\sum_{\{s_v\}}
2^{-F_\Gamma[s]},
\label{eq:general-Gamma-partition-function}
\end{equation}
where the sum is over spin configurations satisfying Eq.~\eqref{eq:general-Gamma-boundary-condition}.
The partition function is dominated by the configuration with the smallest action.
Define
\begin{equation}
T_{AB}(\Gamma)
:=
\min_{\substack{
s_v\in\{0,1\}\\
s|_A=s|_B=1,\,
s|_C=0
}}
F_\Gamma[s].
\label{eq:general-TAB}
\end{equation}
We then obtain
\begin{equation}
\boxed{ \
S_{AB}^{(2)}
\bigl(
\sigma^\Gamma_{AB}
\bigr)
=
T_{AB}(\Gamma)
+
O(1). \ }
\label{eq:general-Gamma-entropy}
\end{equation}

\subsection{Resolving a GHZ membrane}
\label{subsec:resolving-GHZ-membrane}

We now ask when the information recorded by the GHZ membrane can be reconstructed from $AB$.
We define the area of the membrane by
\footnote{
Throughout this paper, the area of a surface is measured in entropy units, absorbing the factor of $1/(4G_N)$ in the gravitational description.
}
\begin{equation}
\operatorname{Area}(\Gamma)
:=
\sum_{e\in\Gamma}\ell_e.
\label{eq:general-Gamma-area}
\end{equation}
The reference systems on $\Gamma$ contain
\begin{equation}
2^{\operatorname{Area}(\Gamma)}
\end{equation}
orthogonal virtual-bond labels.
If all these labels are encoded in mutually distinguishable sectors of $AB$, the entropy of the dephased state should saturate
\begin{equation}
S_{AB}^{(2)}
\bigl(
\sigma^\Gamma_{AB}
\bigr)
\simeq
\operatorname{Area}(\Gamma).
\label{eq:general-entropy-saturation}
\end{equation}
Using Eq.~\eqref{eq:general-Gamma-entropy}, this motivates the criterion for resolving the virtual bonds associated with the GHZ membrane, at leading order
\begin{equation}
T_{AB}(\Gamma)
=
\operatorname{Area}(\Gamma).
\label{eq:general-resolvability-criterion}
\end{equation}

The Ising--OR model immediately gives the upper bound
\begin{equation}
T_{AB}(\Gamma)
\leq
\operatorname{Area}(\Gamma).
\label{eq:T-Gamma-upper-bound}
\end{equation}
To see this, consider the spin configuration aligned with the tripartition surface,
\begin{equation}
s_v
=
\begin{cases}
1,
&v\in V_A\cup V_B,
\\[1mm]
0,
&v\in V_C.
\end{cases}
\label{eq:general-aligned-configuration}
\end{equation}
No undephased edge contributes to the Ising domain-wall term, while every edge on $\Gamma$ contributes once through the OR interaction.
In the following figure, the red curve denotes the tripartition surface $\Gamma$:
\begin{align}
\figbox{2.0}{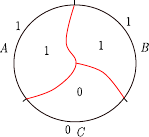}.
\end{align}
Thus, for this spin configuration $s$, we have
\begin{equation}
F_\Gamma[s]
=
\operatorname{Area}(\Gamma).
\end{equation}
The question is therefore whether another spin configuration can lower the action below $\operatorname{Area}(\Gamma)$.
If such a spin configuration exists and lowers the action by an extensive amount, the virtual-bond labels recorded by $\Gamma$ cannot all be resolved with asymptotically unit probability, even by an unrestricted measurement on $AB$.

\paragraph{i) Local minimality of $\Gamma_{BC}$ and $\Gamma_{AC}$:}
A first constraint concerns $\Gamma_{BC}$ and $\Gamma_{AC}$.
Suppose, for example, that a segment of $\Gamma_{BC}$ can be shortened by moving it into $V_B$.
In this case, one can lower the action below $\operatorname{Area}(\Gamma)$ by expanding the $s=0$ region into $V_B$ and replacing part of the OR cost by a shorter ordinary Ising domain wall:
\begin{align}
\figbox{2.0}{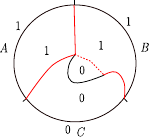}.
\end{align}
Here, solid red denotes portions of the original membrane that continue to contribute through the OR interaction while solid black denotes portions of $\Gamma$ for which both adjacent spins have become zero and therefore no longer contribute. 
Dotted red denotes the new ordinary Ising domain wall.
If the red completion is shorter than the removed black portion, the action is reduced below $\operatorname{Area}(\Gamma)$.
We therefore obtain the constraint
\begin{equation}
\Gamma_{AC},\Gamma_{BC}
\quad
\text{must be locally minimal against deformations that shrink }V_A,V_B\text{, respectively}.
\label{eq:Gamma-AC-BC-condition}
\end{equation}
Deformations that shrink $V_C$ would instead extend the $s=1$ region, leaving the original OR cost in place.

\paragraph{ii) Tri-junction and $\Gamma_{AB}$:}
A second constraint concerns $\Gamma_{AB}$.
A competing spin configuration can expand the $s=0$ region toward $\Gamma_{AB}$, removing part of the original membrane from the OR cost and replacing it by new Ising domain walls:
\begin{align}
\figbox{2.0}{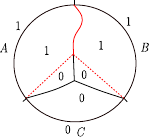}.
\end{align}
Geometrically, this amounts to moving the effective tri-junction along $\Gamma_{AB}$ and completing the remaining $\Gamma_{AC}$ and $\Gamma_{BC}$ segments from the new junction.
If such a deformation decreases the total area, the original configuration cannot satisfy the entropy-saturation condition.
We therefore obtain the constraint
\begin{equation}
\Gamma
\quad
\text{must be minimal as the tri-junction moves along $\Gamma_{AB}$ toward the boundary.}
\label{eq:Gamma-AB-condition}
\end{equation}
This condition does not require $\Gamma_{AB}$ itself to be globally minimal.
In particular, a nonminimal detour of $\Gamma_{AB}$ does not necessarily violate the reconstruction criterion.
As long as the replica spins on both sides of the detour remain equal to one, its contribution to the OR interaction cannot be removed, even if there exists a shorter path connecting the same endpoints.

\begin{figure}
\centering
a)
\includegraphics[width=0.3\textwidth]{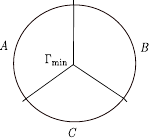}
b)
\includegraphics[width=0.3\textwidth]{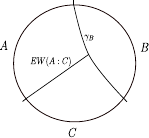}
\caption{Examples of tripartition surfaces that satisfy the entropic criterion. 
a) The tripartite minimal surface. 
b) A union of entanglement wedge cross-section $EW(A:C)$ and a minimal surface $\gamma_B$.
}
\label{fig:criteria}
\end{figure}

The minimal tripartition surface $\Gamma_{\min}$ provides one simple example satisfying the reconstruction criterion (Fig.~\ref{fig:criteria}(a)).
Its $\Gamma_{AC}$ and $\Gamma_{BC}$ segments are locally minimal, while moving the tri-junction point toward the boundary along $\Gamma_{AB}$ can only increase the total area.
Thus $\Gamma_{\min}$ satisfies both geometric conditions discussed above and therefore obeys
\begin{equation}
T_{AB}(\Gamma_{\min})
=
\operatorname{Area}(\Gamma_{\min}).
\end{equation}
However, global minimality is not required to satisfy the reconstruction criterion.\footnote{It is important to distinguish the minimization over replica spin configurations from the minimization over tripartition surfaces.
The GHZ membrane $\Gamma$ is fixed when evaluating $T_{AB}(\Gamma)$, and different choices of $\Gamma$ define different Ising--OR models.
Hence, the minimization over all replica configurations does not require $\Gamma$ itself to be a globally minimal tripartition surface.}
Another class of examples is provided by the membranes involving entanglement wedge cross sections $EW(A:C),EW(B:C)$, associated with one-way LOCC reconstruction~\cite{MoriYoshidaConnectedWedge},
\begin{equation}
\Gamma
=
\gamma_B\cup EW(A:C),
\qquad
\Gamma
=
\gamma_A\cup EW(B:C)
\end{equation}
as shown in Fig.~\ref{fig:criteria}(b).
The relevant $\Gamma_{AC}$ and $\Gamma_{BC}$ segments are geodesics and hence locally minimal.
Moreover, the endpoint of $EW(A:C)$ is chosen to minimize its length along $\gamma_B$, so moving the tri-junction point along $\Gamma_{AB}\subset\gamma_B$ cannot decrease the total area.
The same argument applies with $A$ and $B$ exchanged.

These examples show that the entropic criterion Eq.~\eqref{eq:general-resolvability-criterion} does not select a unique tripartition surface.
Rather, it defines a family of GHZ membranes that can be resolved from $AB$ and hence admit separable reconstruction.

\subsection{Separable reconstruction}
\label{subsec:general-SEP-reconstruction}

Finally, we relate the entropy criterion to reconstruction by separable measurements.
Let
\begin{equation}
\boldsymbol i
=
\{i_e\}_{e\in\Gamma}
\end{equation}
denote the complete set of labels recorded by the GHZ membrane.
Fixing $\boldsymbol i$ disconnects the tensor network into the three regions $V_A$, $V_B$, and $V_C$.
At leading order, the corresponding conditional state takes the product form
\begin{equation}
|\Psi_{\boldsymbol i}\rangle_{ABC}
=
|\psi_{\boldsymbol i}\rangle_A
|\phi_{\boldsymbol i}\rangle_B
|\chi_{\boldsymbol i}\rangle_C.
\end{equation}
The conditional state on $AB$ is therefore supported on the product projector
\begin{equation}
\Pi_{\boldsymbol i}
:=
\pi^A_{\boldsymbol i}
\otimes
\pi^B_{\boldsymbol i}, \qquad \pi^A_{\boldsymbol i}
=
|\psi_{\boldsymbol i}\rangle
\langle\psi_{\boldsymbol i}|,
\quad
\pi^B_{\boldsymbol i}
=
|\phi_{\boldsymbol i}\rangle
\langle\phi_{\boldsymbol i}|.
\end{equation}

The natural separable measurement is obtained from
\begin{equation}
S_\Gamma
:=
\sum_{\boldsymbol i}
\Pi_{\boldsymbol i},
\qquad
M_{\boldsymbol i}
:=
t_\Gamma\Pi_{\boldsymbol i},
\qquad
t_\Gamma
:=
\frac{1}{\|S_\Gamma\|_{\rm op}}.
\label{eq:general-SEP-measurement}
\end{equation}
Since
\begin{equation}
\sigma^\Gamma_{AB}
\simeq
\frac{1}{d_\Gamma}
S_\Gamma,
\label{eq:general-S-sigma}
\end{equation}
the measurement resolves the membrane labels with high probability when the nonzero spectrum of $S_\Gamma$ is concentrated near unity.

The replica calculation directly determines the variance of this spectrum.
Using Eq.~\eqref{eq:general-S-sigma},
\begin{equation}
\frac{1}{d_\Gamma}
\Tr S_\Gamma^2
\simeq
d_\Gamma
\Tr
\left[
\left(
\sigma^\Gamma_{AB}
\right)^2
\right].
\label{eq:general-S-second-moment}
\end{equation}
Let $s_\Gamma$ denote the spin configuration aligned with the original tripartition.
Factoring out its contribution gives
\begin{equation}
\frac{1}{d_\Gamma}
\Tr S_\Gamma^2
\simeq
1+\varepsilon_\Gamma,
\label{eq:general-spectral-variance}
\end{equation}
where
\begin{equation}
\varepsilon_\Gamma
:=
\sum_{s\neq s_\Gamma}
2^{-
\left[
F_\Gamma[s]
-
\operatorname{Area}(\Gamma)
\right]}.
\label{eq:general-epsilon-Gamma}
\end{equation}

For simplicity, we assume that the aligned configuration is the unique dominant saddle and that competing saddles have extensively larger actions.
Consequently, $\varepsilon_\Gamma$ is exponentially small in $n$, $\varepsilon_\Gamma=2^{-\Omega(n)}$.
Standard random-matrix reasoning then suggests that the spectral width of $S_\Gamma$ around unity is of order $\varepsilon_\Gamma^{1/2}$, so that
\begin{equation}
\|S_\Gamma\|_{\rm op}
=
1+O\left(
\varepsilon_\Gamma^{1/2}
\right).
\label{eq:general-random-matrix-edge}
\end{equation}
The product projectors in Eq.~\eqref{eq:general-SEP-measurement} can therefore be normalized with
\begin{equation}
t_\Gamma
=
1-
O\left(
\varepsilon_\Gamma^{1/2}
\right),
\end{equation}
which approaches unity exponentially fast with $n$.
The GHZ-membrane labels can thus be resolved by a separable measurement with asymptotically unit probability. 
\footnote{
Strictly speaking, a rigorous proof requires a bound on the largest eigenvalue of $S_\Gamma$. We expect that the two-tensor analysis suggests a natural concentration-based route for general random tensor networks.
}

This gives a separable reconstruction protocol for any GHZ membrane satisfying
\begin{equation}
T_{AB}(\Gamma)
=
\operatorname{Area}(\Gamma).
\label{eq:general-SEP-proposal}
\end{equation}
Once the membrane labels are resolved, fixing them disconnects the tensor network into the regions $V_A(\Gamma)$, $V_B(\Gamma)$, and $V_C(\Gamma)$.
The degrees of freedom in $V_A(\Gamma)$ and $V_B(\Gamma)$ can then be reconstructed separately from $A$ and $B$.
We therefore define the SEP reconstruction region associated with the GHZ-membrane construction as \footnote{
We note that this region is defined within our GHZ-membrane construction.
Whether more general separable operations can further enlarge the reconstructable region remains an open question.
}
\begin{equation}
\mathcal R_{\rm SEP}(A:B)
:=
\bigcup_{\Gamma\,:\,
T_{AB}(\Gamma)=\operatorname{Area}(\Gamma)}
\left[
V_A(\Gamma)
\cup
V_B(\Gamma)
\right].
\label{eq:general-SEP-region}
\end{equation}
In the next section, we study this region explicitly in vacuum AdS.

In the above discussion, we first choose a tripartition surface $\Gamma$ and then examine whether it satisfies the entropy criterion for separable reconstruction.
In appendix~\ref{app:bipartite-dephasing}, we present an alternative approach in which we instead dephase the virtual bonds along a bipartition surface, and the subsequent replica calculation determines a tripartition surface satisfying the entropy criterion.
The two approaches yield equivalent characterizations of the SEP reconstruction region.

\section{Reconstruction regions in vacuum AdS$_3$}
\label{sec:vacuum-AdS3}

We now study the reconstruction region determined by the GHZ-membrane criterion in vacuum AdS$_3$.
Our main goal is to compare it with the region associated with the minimal tripartition surface and with the regions accessible by one-way LOCC.
We will find that the one-way-LOCC regions are always contained in the SEP reconstruction region, while separable measurements can access additional bulk regions beyond both one-way LOCC and the minimal tripartition surface.

\subsection{Three neighboring boundary regions}
\label{subsec:three-neighboring-regions}

\begin{figure}
\centering
\includegraphics[width=0.8\textwidth]{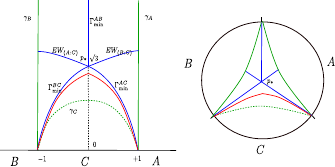}
\caption{
Four types of bulk reconstruction regions associated with different classes of boundary operations.
LO: bounded by the RT surfaces $\gamma_A$ and $\gamma_B$ (solid green lines).
One-way-LOCC: bounded by $\Gamma_{\min}^{BC}$ and $\Gamma_{\min}^{AC}$ (blue lines).
SEP: bounded by the red line.
FULL: bounded by $\gamma_C$ (dotted green line).
}
\label{fig_reconstruction_region}
\end{figure}

We first consider three neighboring boundary regions $A$, $B$, and $C$ (Fig.~\ref{fig_reconstruction_region}).
We use upper-half-plane coordinates $(x,z)$ and, by a boundary conformal transformation, place the three boundary junctions at
\begin{equation}
x=-1,
\qquad
x=1,
\qquad
x=\infty,
\end{equation}
corresponding to the $BC$, $CA$, and $AB$ junctions, respectively.
Thus
\begin{equation}
B=(-\infty,-1),
\qquad
C=(-1,1),
\qquad
A=(1,\infty).
\end{equation}
In these coordinates, the RT surfaces $\gamma_B$ and $\gamma_A$ are the vertical geodesics $x=-1$ and $x=1$, while
\begin{equation}
\gamma_C:
\qquad
x^2+z^2=1.
\end{equation}
Since any three distinct boundary points are related by a boundary conformal transformation, the discussion applies to arbitrary nonzero sizes of $A$, $B$, and $C$.

The minimal tripartition surface has a tri-junction at
\begin{equation}
P_*=(0,\sqrt{3}),
\end{equation}
where the three geodesic segments meet at $120^\circ$.
The $AC$ and $BC$ segments lie on
\begin{equation}
\Gamma_{AC}^{\min}:
\qquad
(x+1)^2+z^2=4,
\qquad
\Gamma_{BC}^{\min}:
\qquad
(x-1)^2+z^2=4,
\end{equation}
while $\Gamma_{AB}^{\min}$ is the vertical geodesic $x=0$ extending from $P_*$ to the boundary point at infinity.
We denote the union of the bulk regions associated with $A$ and $B$ in the minimal tripartition by
\begin{equation}
V_{AB}^{\min}
=
V_A(\Gamma_{\min})\cup V_B(\Gamma_{\min}).
\end{equation}

We denote by $K(A:C)$ the reconstruction region associated with one-way LOCC from $B$ to $A$, including the individual entanglement wedge $\mathcal E_B$.
This region is bounded by the entanglement wedge cross section $EW(A:C)$ and the RT surface $\gamma_B$.
Similarly, $K(B:C)$ denotes the corresponding reconstruction region for one-way LOCC from $A$ to $B$, including $\mathcal E_A$.

The one-way-LOCC cross sections follow the same geodesics as $\Gamma_{AC}^{\min}$ and $\Gamma_{BC}^{\min}$, but continue beyond $P_*$ until they reach $\gamma_B$ and $\gamma_A$, respectively, as illustrated in Fig.~\ref{fig_reconstruction_region}.
Consequently,
\begin{equation}
K(A:C)\cup K(B:C)
=
V_{AB}^{\min}.
\label{eq:ABC-LOCC-equals-minimal}
\end{equation}
The union of the two one-way-LOCC reconstruction regions therefore coincides with the region reconstructed by the SEP protocol associated with the minimal tripartition membrane $\Gamma_{\min}$.

The separable reconstruction criterion admits a larger family of GHZ membranes than the minimal tripartition surface alone.
Consider a geodesic tripartition $\Gamma(P)$ whose three segments meet at
\begin{equation}
P=(x,z).
\end{equation}
For a fixed junction $P$, the entropy criterion for separable reconstruction can be evaluated analytically and is satisfied when
\begin{equation}
z^2
\geq
1+x^2+2\sqrt{x^4-x^2+1}.
\label{eq:ABC-SEP-condition}
\end{equation}
Thus Eq.~\eqref{eq:ABC-SEP-condition} defines a continuous region of allowed tri-junction positions in the $(x,z)$ plane.
The minimal tripartition surface corresponds to the special point $P_*=(0,\sqrt{3})$ on the boundary of this region.

Each allowed junction $P$ defines a different reconstructable region $V_A(\Gamma(P))\cup V_B(\Gamma(P))$.
Taking the union over all allowed membranes produces the full SEP reconstruction region $\mathcal R_{\rm SEP}(A:B)$.
Because asymmetric allowed junctions can move the corresponding membrane into the region assigned to $C$ by $\Gamma_{\min}$, this union extends strictly beyond $V_{AB}^{\min}$.
The resulting region is illustrated in Fig.~\ref{fig_reconstruction_region}, and its boundary is derived in Appendix~\ref{app:AdS3-reconstruction}.
Combining this with Eq.~\eqref{eq:ABC-LOCC-equals-minimal}, we obtain
\begin{equation}
K(A:C)\cup K(B:C)
=
V_{AB}^{\min}
\subsetneq
\mathcal R_{\rm SEP}(A:B).
\label{eq:ABC-region-hierarchy}
\end{equation}
Thus separable measurements access bulk information beyond the one-way-LOCC reconstruction region.

\subsection{Reflection-symmetric separated regions}
\label{subsec:separated-regions}

We next consider two separated boundary regions $A$ and $B$ arranged symmetrically.
We place the four boundary junctions at
\begin{equation}
-1,
\qquad
-\kappa,
\qquad
\kappa,
\qquad
1,
\end{equation}
and take
\begin{equation}
A=(-1,-\kappa),
\qquad
C_A=(-\kappa,\kappa),
\qquad
B=(\kappa,1),
\end{equation}
with $C_B$ the complementary interval through infinity and $C=C_A\cup C_B$.

This geometry exhibits three distinct transitions as $\kappa$ is decreased.
The entanglement wedge of $AB$ first becomes connected at $\kappa_{\rm conn}$, the minimal tripartition surface changes topology at $\kappa_\Gamma$, and the nontrivial one-way-LOCC region appears at $\kappa_{\rm EW}$.
Their ordering is
\begin{equation}
\kappa_{\rm EW}
\simeq0.0470
<
\kappa_\Gamma
\simeq0.0767
<
\kappa_{\rm conn}
=
3-2\sqrt{2}
\simeq0.1716.
\label{eq:kappa-hierarchy}
\end{equation}
The corresponding surfaces and transition points are summarized in Appendix~\ref{app:AdS3-reconstruction}.

The hierarchy in Eq.~\eqref{eq:kappa-hierarchy} divides the geometry into four distinct reconstruction regimes.

\paragraph{i) Disconnected entanglement wedge, $\kappa>\kappa_{\rm conn}$.}
The entanglement wedge of $AB$ is disconnected, so there is no bulk region accessible jointly from $AB$ beyond the individual entanglement wedges.
The minimal tripartition surface is simply the union of the local RT surfaces, and the one-way-LOCC regions are also local.
Thus all reconstruction regions coincide,
\begin{equation}
\mathcal E_A\cup\mathcal E_B
=
K(A:C)\cup K(B:C)
=
V_{AB}^{\min}
=
\mathcal R_{\rm SEP}(A:B)
=
\mathcal E_{AB}.
\end{equation}

\paragraph{ii) Connected entanglement wedge with a disconnected tripartition, $\kappa_\Gamma<\kappa<\kappa_{\rm conn}$.}
The entanglement wedge $\mathcal E_{AB}$ is now connected, but the minimal tripartition surface remains the disconnected configuration $\gamma_A\cup\gamma_B$.
The one-way-LOCC regions also remain local.
In Appendix~\ref{app:AdS3-reconstruction}, we show that the SEP reconstruction region coincides with the union of the individual entanglement wedges whenever the unique minimal tripartition surface is disconnected.
Consequently,
\begin{equation}
\mathcal E_A\cup\mathcal E_B
=
K(A:C)\cup K(B:C)
=
V_{AB}^{\min}
=
\mathcal R_{\rm SEP}(A:B)
\subsetneq
\mathcal E_{AB}.
\end{equation}
Thus the connected entanglement wedge already contains bulk information that is inaccessible to our SEP reconstruction protocol.

\paragraph{iii) Connected tripartition but local one-way LOCC, $\kappa_{\rm EW}<\kappa<\kappa_\Gamma$.}
At $\kappa=\kappa_\Gamma$, the minimal tripartition surface becomes connected and develops two bulk tri-junctions.
The one-way-LOCC regions, however, remain the ordinary local wedges until the later transition at $\kappa_{\rm EW}$.
Thus the minimal-tripartition construction has already enlarged the reconstructable region, while one-way LOCC has not.
Furthermore, asymmetric GHZ membranes can enlarge the SEP reconstruction region beyond $V_{AB}^{\min}$ throughout this regime, as shown in Appendix~\ref{app:AdS3-reconstruction}.
We therefore obtain
\begin{equation}
\mathcal E_A\cup\mathcal E_B
=
K(A:C)\cup K(B:C)
\subsetneq
V_{AB}^{\min}
\subsetneq
\mathcal R_{\rm SEP}(A:B)
\subsetneq
\mathcal E_{AB}.
\end{equation}
The SEP criterion therefore includes a nontrivial reconstruction region even before the one-way-LOCC reconstruction becomes nonlocal.

\paragraph{iv) Nontrivial one-way LOCC, $0<\kappa<\kappa_{\rm EW}$.}
At $\kappa=\kappa_{\rm EW}$, the relative ordering of the minimal-tripartition and one-way-LOCC regions changes.
Below this transition, the entanglement-wedge cross sections $EW(A:C)$ and $EW(B:C)$ become nontrivial, and the one-way-LOCC regions grow beyond $V_{AB}^{\min}$.
The associated GHZ membranes $\gamma_B\cup EW(A:C)$ and $\gamma_A\cup EW(B:C)$ satisfy the reconstruction criterion, so these enlarged one-way-LOCC regions are contained in $\mathcal R_{\rm SEP}(A:B)$.
Moreover, asymmetric GHZ membranes can extend still farther.
We therefore obtain
\begin{equation}
\mathcal E_A\cup\mathcal E_B
\subsetneq
V_{AB}^{\min}
\subsetneq
K(A:C)\cup K(B:C)
\subsetneq
\mathcal R_{\rm SEP}(A:B)
\subsetneq
\mathcal E_{AB}.
\label{eq:separated-region-hierarchy}
\end{equation}
An explicit example of such an asymmetric membrane is given in Appendix~\ref{app:AdS3-reconstruction}.

It is worth emphasizing that $V_{AB}^{\min}$ and $K(A:C)\cup K(B:C)$ are therefore not ordered in the same way throughout the phase diagram.
For $\kappa_{\rm EW}<\kappa<\kappa_\Gamma$, the minimal-tripartition region is larger, whereas for $0<\kappa<\kappa_{\rm EW}$ the one-way-LOCC region extends beyond it.
Given the relation between the minimal tripartition surface and the relative entropy of entanglement, it would be interesting to understand the information-theoretic significance of this change in ordering.

\section{Outlook}\label{sec:outlook}

In this work, we studied bulk reconstruction under separable operations acting on two boundary regions $A$ and $B$.
We identified a mechanism in which a separable measurement first resolves information carried by internal virtual bonds and thereby changes the effective entanglement structure, after which additional bulk degrees of freedom become locally reconstructable.
These results suggest several broader perspectives and open questions concerning the operational structure of bulk reconstruction and the role of entanglement in encoding spacetime connectivity.

\paragraph{Operational hierarchy of bulk reconstruction.}

One implication is that bulk reconstruction admits a finer operational structure than the usual distinction between reconstruction from $A$, from $B$, or from the full subsystem $AB$.
The hierarchy
\begin{equation}
\mathrm{LO}
\subsetneq
\mathrm{1WAY\text{-}LOCC}
\subsetneq
\mathrm{SEP}
\subsetneq
\mathrm{FULL}
\end{equation}
can be reflected directly in distinct reconstruction regions in the bulk.
In this sense, the position of a bulk degree of freedom relative to these regions provides information about the class of boundary operations required for its reconstruction.
Entanglement wedge reconstruction determines the full region accessible from $AB$, while the intermediate regions resolve how much nonlocal processing is needed to access different parts of that wedge.
Related questions concerning the nature of quantum correlations encoded in the entanglement wedge have been studied in Refs.~\cite{LiMoriYoshida2026, Mori2025QuantumCorrelation}.

This operational refinement may be useful more broadly in holography and quantum gravity.
For spatially separated boundary regions, the distinction between local operations, classical communication, separable measurements, and unrestricted joint operations is closely tied to the physical restrictions under which reconstruction is performed~\cite{MoriYoshidaBabyUniverse}.
It would be interesting to understand how this hierarchy is modified in time-dependent settings, where causal constraints on communication and joint operations become important.
Black hole geometries provide a particularly natural setting for this question, since reconstruction across or behind horizons is already closely connected to the availability of different boundary regions and to the operations that can be performed on them.
More generally, an operational classification of reconstruction may provide a way to sharpen the relation between bulk locality, causality, and boundary information processing.

\paragraph{Virtual bonds and spacetime connectivity.}

A second perspective comes from the role of the virtual bond itself.
In the two-tensor network, the internal bond does more than connect two tensors algebraically.
Its virtual label records how the two sides are glued together through entanglement.
This information cannot be resolved from either boundary subsystem separately, but it can be accessed by an appropriate separable measurement on $AB$.
Once the virtual information is resolved, the shared bond no longer acts as an unresolved source of entanglement between the two sides, and the remaining bulk degrees of freedom become locally reconstructable.
The reconstruction therefore naturally separates into two steps,
\begin{equation}
\text{resolve the virtual-bond information}
\quad\longrightarrow\quad
\text{reconstruct locally}.
\end{equation}

This picture is suggestive from the viewpoint of emergent spacetime.
In tensor networks, virtual bonds encode the entanglement structure that ties neighboring bulk regions together, and resolving their labels amounts to learning part of this gluing information.
In a continuum gravitational description, one may expect analogous information to be associated with degrees of freedom localized near entangling surfaces, such as edge modes, although the precise correspondence remains unclear.
The GHZ membrane introduced here can be viewed as a way of coherently recording such gluing information along an extended bulk cut.
Understanding whether this virtual-bond information has a direct gravitational realization may therefore help clarify how entanglement organizes the connectivity of semiclassical spacetime~\cite{SusskindGHZ,Jiang:2025iet,JiangLiuBookletWormholes}.

\paragraph{Quantum-information perspective.}
The two-tensor construction also provides a natural state-discrimination problem that may be of independent interest in quantum information.
Conditioned on the virtual label $i$, the states take the form
\begin{equation}
\rho_{AB}^{(i)}
\simeq
\frac{1}{c_Ac_B}
\Pi_{A,i}\otimes\Pi_{B,i},
\end{equation}
where $\Pi_{A,i}$ and $\Pi_{B,i}$ are independent random projectors, while the same label $i$ is shared between the two subsystems.
While the rank-one version of the closely related random-product-projector problem was studied previously in Ref.~\cite{AmbainisHarrowHastings2012}, our construction naturally leads to the problem of distinguishing products of random high-rank subspaces.

We have shown that, in a certain regime of subsystem dimensions, the optimal success probabilities under one-way LOCC and SEP satisfy
\begin{equation}
P_{\rm succ}^{\rm 1WAY}
=
2^{-\Omega(n)},
\qquad
P_{\rm succ}^{\rm SEP}
=
1-o(1).
\end{equation}
An important open question is whether this separation persists under unrestricted two-way LOCC.
More generally, it would be interesting to characterize the discrimination power of LOCC and SEP for such ensembles as a function of the subsystem dimensions, the ranks of the random projectors, and the number of labels.

\subsection*{Acknowledgment}

We thank Tadashi Takayanagi for useful discussions. 
We acknowledge mild use of GPT5 and 6 for assistance with writing throughout the paper and extensive use in developing proofs in appendix~\ref{sec:proofs}.
Research at Perimeter Institute is supported in part by the Government of Canada through the Department of Innovation, Science and Economic Development and by the Province of Ontario through the Ministry of Colleges and Universities. 
This work was supported by the RIKEN TRIP initiative and JSPS KAKENHI Grant Number 23KJ1154, 24K17047.

\appendix

\section{Technical details}\label{sec:proofs}

\subsection{Matrix Chernoff inequality}\label{sec:Chernoff}

The estimate used in the main text can be made rigorous using the matrix Chernoff inequality for sums of independent random positive operators~\cite{Tropp2012}.
We state the bound in a form that will also be useful below.

\begin{lemma}[Matrix Chernoff]
\label{lem:matrix-chernoff}
Let $X_1,\ldots,X_N$ be independent positive semidefinite operators on a $D$-dimensional Hilbert space.
Suppose that
\begin{equation}
0\leq X_k\leq L I
\end{equation}
for every $k$, and that
\begin{equation}
\sum_{k=1}^N \mathbb E X_k=\mu I.
\label{eq:chernoff-mean}
\end{equation}
Then, for $0<\delta<1$,
\begin{equation}
\Pr\left[
\left\|
\sum_{k=1}^N X_k-\mu I
\right\|_{\mathrm{op}}
>
\delta\mu
\right]
\leq
2D
\exp\left[
-\frac{\delta^2\mu}{3L}
\right].
\label{eq:matrix-chernoff-simple}
\end{equation}
Equivalently, except with the probability shown above,
\begin{equation}
(1-\delta)\mu I
\leq
\sum_{k=1}^N X_k
\leq
(1+\delta)\mu I.
\label{eq:matrix-chernoff-operator}
\end{equation}
\end{lemma}

This is the matrix analogue of the usual Chernoff bound for sums of independent bounded positive random variables.
The operator bound controls the entire spectrum simultaneously, rather than a fixed matrix element, at the cost of the dimension-dependent prefactor $D$.

We apply Lemma~\ref{lem:matrix-chernoff} to
\begin{equation}
X_j=\Pi_j.
\end{equation}
Since each $\Pi_j$ is a projector,
\begin{equation}
0\leq\Pi_j\leq I_A,
\qquad
L=1.
\end{equation}
Furthermore, Eq.~\eqref{eq:one-tensor-S-mean} gives
\begin{equation}
D=a,
\qquad
\mu=\frac{cm}{a}.
\end{equation}
Therefore
\begin{equation}
\Pr\left[
\left\|
S-\frac{cm}{a}I_A
\right\|_{\mathrm{op}}
>
\delta\frac{cm}{a}
\right]
\leq
2a
\exp\left[
-\frac{\delta^2cm}{3a}
\right].
\label{eq:one-tensor-S-concentration}
\end{equation}

In the regime considered in the main text, the logarithmic dimensions obey the corresponding inequalities with an extensive gap.
Consequently, $cm/a$ grows exponentially with the system size, and the right-hand side of Eq.~\eqref{eq:one-tensor-S-concentration} is doubly exponentially small.
With overwhelming probability,
\begin{equation}
(1-\delta)\frac{cm}{a}I_A
\leq
S
\leq
(1+\delta)\frac{cm}{a}I_A.
\end{equation}
In particular,
\begin{equation}
(1-\delta)\frac{cm}{a}
\leq
\|S\|_{\rm op}
\leq
(1+\delta)\frac{cm}{a}.
\label{eq:one-tensor-S-norm-bound}
\end{equation}
Thus, at leading order,
\begin{equation}
t
=
\frac{1}{\|S\|_{\rm op}}
\simeq
\frac{a}{cm},
\label{eq:one-tensor-t-result}
\end{equation}
which gives the success probability quoted in the main text.

\subsection{Proof of Lemma~\ref{lem:random-product-projectors}}\label{app:2TN-proof}

We prove the upper bound on
\begin{equation}
S
=
\sum_{i=1}^r
\Pi_{A,i}\otimes\Pi_{B,i}.
\end{equation}
We introduce
\begin{equation}
\lambda
:=
\lambda_{\rm 2TN}
=
\frac{r c_Ac_B}{ab},
\qquad
\mu_A
:=
\frac{r c_A}{a}.
\end{equation}
The assumptions of the lemma imply
\begin{equation}
\lambda=2^{-\Omega(n)},
\qquad
\mu_A=2^{\Omega(n)},
\qquad
c_B=2^{\Omega(n)}.
\label{eq:2TN-proof-scaling}
\end{equation}

\paragraph{Purification and decomposition into physical $B$ directions.}

Recall the GHZ-purified state introduced in Eq.~\eqref{eq:2TN-reference-state},
\begin{equation}
|\widetilde\Psi\rangle_{A C_A B C_B\bar R}
\simeq
\frac{1}{\sqrt r}
\sum_{i=1}^r
|\psi_i\rangle_{A C_A}
|\phi_i\rangle_{B C_B}
|i\rangle_{\bar R}.
\end{equation}
Using the flat-spectrum approximation
\begin{equation}
\rho_A^{(i)}
\simeq
\frac{1}{c_A}\Pi_{A,i},
\qquad
\rho_B^{(i)}
\simeq
\frac{1}{c_B}\Pi_{B,i},
\end{equation}
the corresponding reduced state on $AB$ is
\begin{equation}
\sigma_{AB}
:=
\Tr_{C_A C_B\bar R}
|\widetilde\Psi\rangle\langle\widetilde\Psi|
\simeq
\frac{1}{r c_Ac_B}
\sum_{i=1}^r
\Pi_{A,i}\otimes\Pi_{B,i}
=
\frac{1}{r c_Ac_B}S.
\label{eq:2TN-S-from-purification}
\end{equation}
Therefore
\begin{equation}
\|S\|_{\rm op}
\simeq
r c_Ac_B
\|\sigma_{AB}\|_{\rm op}.
\label{eq:2TN-S-sigmaAB}
\end{equation}

Since $|\widetilde\Psi\rangle$ purifies $\sigma_{AB}$, consider the complementary reduced state
\begin{equation}
\sigma_{C_A C_B\bar R}
:=
\Tr_{AB}
|\widetilde\Psi\rangle\langle\widetilde\Psi|.
\end{equation}
The two reduced states $\sigma_{AB}$ and $\sigma_{C_A C_B\bar R}$ have the same nonzero eigenvalues.
Equation~\eqref{eq:2TN-S-from-purification} therefore gives
\begin{equation}
\|S\|_{\rm op}
\simeq
r c_Ac_B
\|\sigma_{C_A C_B\bar R}\|_{\rm op}.
\label{eq:2TN-S-complement}
\end{equation}

We now resolve the trace over $B$ in a fixed basis $\{|v\rangle_B\}_{v=1}^b$.
This gives
\begin{equation}
\sigma_{C_A C_B\bar R}
=
\sum_{v=1}^b
\Tr_A
\left[
{}_B\langle v|
\widetilde\Psi\rangle\langle\widetilde\Psi
|v\rangle_B
\right].
\end{equation}
Here it is convenient to define the positive operators
\begin{equation}
X_v
:=
r c_Ac_B\,
\Tr_A
\left[
{}_B\langle v|
\widetilde\Psi\rangle\langle\widetilde\Psi
|v\rangle_B
\right].
\label{eq:2TN-Xv}
\end{equation}
Then $r c_Ac_B\,
\sigma_{C_A C_B\bar R}
=
\sum_{v=1}^b X_v$,
and hence
\begin{equation}
\boxed{
\|S\|_{\rm op}
\simeq
\left\|
\sum_{v=1}^b X_v
\right\|_{\rm op}.
}
\label{eq:2TN-S-spectrum-X}
\end{equation}

\paragraph{Norm of a single physical slice.}

We first show that each $X_v$ has operator norm of order $\lambda$.
More precisely, for any fixed $\alpha,\beta>0$, we will show that, with high probability,
\begin{equation}
0\leq X_v
\leq
(1+\alpha)(1+\beta)\lambda\,
I_{C_A C_B\bar R}
\label{eq:Xv-uniform-bound}
\end{equation}
for every $v$.

To estimate $\|X_v\|_{\rm op}$, we use the same purification argument after projecting the subsystem $B$ onto a fixed basis state $|v\rangle_B$.
By definition,
\begin{equation}
X_v
=
r c_Ac_B\,
\Tr_A
\left[
{}_B\langle v|
\widetilde\Psi\rangle\langle\widetilde\Psi
|v\rangle_B
\right].
\end{equation}
Rather than evaluating this reduced operator directly, we consider the complementary reduced operator on $A$ obtained from the same projected pure state.
The two operators have the same nonzero eigenvalues.

For each label $i$, define
\begin{equation}
w_{vi}
:=
\langle v|\Pi_{B,i}|v\rangle.
\label{eq:w-vi}
\end{equation}
Using the flat-spectrum approximation, the complementary reduced operator is
\begin{equation}
r c_Ac_B\,
\Tr_{C_A C_B\bar R}
\left[
{}_B\langle v|
\widetilde\Psi\rangle\langle\widetilde\Psi
|v\rangle_B
\right]
\simeq
\sum_{i=1}^r
w_{vi}\Pi_{A,i}.
\end{equation}
Hence
\begin{equation}
\|X_v\|_{\rm op}
\simeq
\left\|
\sum_{i=1}^r
w_{vi}\Pi_{A,i}
\right\|_{\rm op}.
\end{equation}
Since all $w_{vi}$ are nonnegative,
\begin{equation}
\sum_{i=1}^r
w_{vi}\Pi_{A,i}
\leq
\left(\max_i w_{vi}\right)
\sum_{i=1}^r
\Pi_{A,i},
\end{equation}
and therefore
\begin{equation}
\|X_v\|_{\rm op}
\leq
\left(\max_i w_{vi}\right)
\left\|
\sum_{i=1}^r
\Pi_{A,i}
\right\|_{\rm op}.
\label{eq:Xv-product-bound}
\end{equation}
Thus it remains to estimate the largest weight $w_{vi}$ and the norm of the $A$-side projector sum.

The first factor involving the $A$-side projectors is the same random-projector sum encountered in the one-tensor problem.
Since
\begin{equation}
\mathbb E\,\Pi_{A,i}
=
\frac{c_A}{a}I_A,
\end{equation}
the matrix Chernoff inequality (lemma~\ref{lem:matrix-chernoff}) gives
\begin{equation}
\Pr\left[
\left\|
\sum_{i=1}^r
\Pi_{A,i}
\right\|_{\rm op}
>
(1+\alpha)\mu_A
\right]
\leq
a\exp\left[-\mu_A h(\alpha)\right],
\label{eq:A-projector-tail}
\end{equation}
where
\begin{equation}
h(z)
=
(1+z)\log(1+z)-z.
\end{equation}

We next estimate the weights $w_{vi}$.
In the Gaussian realization of the random $c_B$-dimensional support subspaces, one may write
\begin{equation}
w_{vi}
\simeq
\sum_{\nu=1}^{c_B}
|H_{v\nu i}|^2,
\end{equation}
where the Gaussian coefficients have variance $1/b$.
Thus $b w_{vi}$ is a sum of $c_B$ independent exponential random variables of unit mean.
A standard Chernoff bound gives
\begin{equation}
\Pr\left[
w_{vi}
>
(1+\beta)\frac{c_B}{b}
\right]
\leq
\exp\left[-c_Bh(\beta)\right].
\end{equation}
There are $br$ pairs $(v,i)$.
Applying the union bound therefore gives
\begin{equation}
\Pr\left[
\max_{v,i}w_{vi}
>
(1+\beta)\frac{c_B}{b}
\right]
\leq
br\exp\left[-c_Bh(\beta)\right].
\label{eq:H-weight-tail}
\end{equation}

Outside the exceptional events in Eqs.~\eqref{eq:A-projector-tail} and \eqref{eq:H-weight-tail}, we have
\begin{equation}
\left\|
\sum_{i=1}^r
\Pi_{A,i}
\right\|_{\rm op}
\leq
(1+\alpha)\frac{r c_A}{a}
\end{equation}
and
\begin{equation}
\max_{v,i}w_{vi}
\leq
(1+\beta)\frac{c_B}{b}.
\end{equation}
Substituting these estimates into Eq.~\eqref{eq:Xv-product-bound} gives
\begin{equation}
\|X_v\|_{\rm op}
\leq
(1+\alpha)(1+\beta)
\frac{r c_Ac_B}{ab}
=
(1+\alpha)(1+\beta)\lambda
\end{equation}
simultaneously for all $v$, which proves Eq.~\eqref{eq:Xv-uniform-bound}.

\paragraph{Concentration of $\sum_v X_v$.}

We now apply matrix concentration to the sum $\sum_v X_v$.
For a fixed realization of the $A$-side tensor $G$, different values of $v$ correspond to independent rows of the Gaussian tensor $H$, and hence $X_1,\ldots,X_b$ are independent positive operators.
Averaging over $H$ gives\footnote{To obtain this identity exactly, replace the $A$-side blocks by their Haar support isometries. The Gaussian $B$-side blocks can be converted back to their support projectors at the end using concentration of their Gram matrices.}
\begin{equation}
\mathbb E_H X_v
=
\frac{1}{b}
I_{C_A C_B\bar R},
\qquad
\sum_{v=1}^b
\mathbb E_H X_v
=
I_{C_A C_B\bar R}.
\label{eq:Xv-mean}
\end{equation}

There is a minor technical point in applying the matrix Chernoff inequality.
The Gaussian realization is formally unbounded, whereas Eq.~\eqref{eq:Xv-uniform-bound} holds only with high probability.
This can be handled by truncating each $X_v$ on the corresponding high-probability event.
The truncation preserves independence, and the probability that it modifies any of the $X_v$ is exponentially suppressed by Eq.~\eqref{eq:H-weight-tail}.
Together with Eq.~\eqref{eq:A-projector-tail}, the truncated operators satisfy
\begin{equation}
0
\leq
X_v
\leq
(1+\alpha)(1+\beta)\lambda\,
I_{C_A C_B\bar R}
\end{equation}
up to the corresponding negligible failure probability.

Applying the matrix Chernoff upper-tail bound and including the two exceptional events discussed above gives
\begin{align}
\Pr\left[
\left\|
\sum_{v=1}^b X_v
\right\|_{\rm op}
>
1+\epsilon
\right]
\leq{}&
a\exp\left[-\mu_A h(\alpha)\right]
+
br\exp\left[-c_B h(\beta)\right]
\nonumber\\
&
+
r c_Ac_B
\exp\left[
-\frac{h(\epsilon)}
{(1+\alpha)(1+\beta)\lambda}
\right].
\label{eq:Xv-total-tail}
\end{align}

We choose
\begin{equation}
\alpha=\beta=\frac{1}{n},
\qquad
\epsilon=\lambda^{1/4}.
\end{equation}
Using
\begin{equation}
h(z)=\frac{z^2}{2}+O(z^3)
\end{equation}
for small $z$, the three exponents in Eq.~\eqref{eq:Xv-total-tail} scale, up to constant factors, as
\begin{equation}
\frac{\mu_A}{n^2},
\qquad
\frac{c_B}{n^2},
\qquad
\lambda^{-1/2}.
\end{equation}
Under the extensive-gap assumptions,
\begin{equation}
\mu_A=2^{\Omega(n)},
\qquad
c_B=2^{\Omega(n)},
\qquad
\lambda=2^{-\Omega(n)},
\end{equation}
so all three exponents grow exponentially with $n$, while the prefactors in Eq.~\eqref{eq:Xv-total-tail} grow at most exponentially.
Therefore, except with probability doubly exponentially small in $n$,
\begin{equation}
\left\|
\sum_{v=1}^b X_v
\right\|_{\rm op}
\leq
1+\lambda^{1/4}.
\end{equation}
Using Eq.~\eqref{eq:2TN-S-spectrum-X}, we conclude
\begin{equation}
\|S\|_{\rm op}
\leq
1+O\left(\lambda^{1/4}\right).
\end{equation}
This proves Lemma~\ref{lem:random-product-projectors}.

\subsection{Obstruction to one-way LOCC}
\label{app:1WAY-LOCC}

We show that the same two-tensor ensemble that can be resolved by a separable measurement remains inaccessible to one-way LOCC in the large-dimension limit.
We focus on communication from $B$ to $A$; the opposite direction follows by exchanging $A$ and $B$.

Recall that, conditioned on the virtual-bond label $i$, the state on $AB$ takes the product form
\begin{equation}
\rho_{AB}^{(i)}
=
\rho_A^{(i)}
\otimes
\rho_B^{(i)},
\end{equation}
where $\rho_A^{(i)}$ and $\rho_B^{(i)}$ are approximately maximally mixed on random subspaces of dimensions $c_A$ and $c_B$, respectively.

Consider an arbitrary one-way LOCC protocol in which $B$ performs the first measurement, obtains an outcome $y$, and communicates $y$ to $A$.
Let $\{N_y\}$ denote the POVM on $B$, and let $\{M_{i|y}\}$ denote the conditional POVM used by $A$ to guess the label $i$.
The average success probability is given by
\begin{equation}
P_{\rm succ}^{B\rightarrow A}
=
\frac{1}{r}
\sum_{i,y}
\Tr\!\left(
N_y\rho_B^{(i)}
\right)
\Tr\!\left(
M_{i|y}\rho_A^{(i)}
\right).
\label{eq:oneway-success}
\end{equation}
Below, we show that
\begin{equation}
P_{\rm succ}^{B\rightarrow A}
\leq
K
\left(
\frac{b}{r c_B}
+
\frac{a}{r c_A}
\right)
\label{eq:oneway-final-bound}
\end{equation}
with some positive constant $K>0$ independent of the exponentially large dimensions.

The flatness of the conditional states on $A$ implies
\begin{equation}
\rho_A^{(i)}
\simeq
\frac{1}{c_A}\Pi_{A,i},
\end{equation}
and therefore
\begin{equation}
\Tr\!\left(
M_{i|y}\rho_A^{(i)}
\right)
\lesssim
\frac{1}{c_A}
\Tr M_{i|y}.
\end{equation}
Since $\sum_iM_{i|y}=I_A$, we have
\begin{equation}
\sum_i
\Tr\!\left(
M_{i|y}\rho_A^{(i)}
\right)
\lesssim
\frac{a}{c_A}.
\end{equation}

Observe also that each term satisfies
\begin{equation}
0
\leq
\Tr\!\left(
M_{i|y}\rho_A^{(i)}
\right)
\leq
1.
\end{equation}
For a fixed outcome $y$, the sum over $i$ in Eq.~\eqref{eq:oneway-success} is therefore bounded by assigning the available weight to the largest values of $\Tr(N_y\rho_B^{(i)})$.
Up to an order-one enlargement of the subset size, which is absorbed into the implicit constant, this gives
\begin{align}
\sum_i
\Tr\!\left(
N_y\rho_B^{(i)}
\right)
\Tr\!\left(
M_{i|y}\rho_A^{(i)}
\right)
&\lesssim
\max_{|S|\leq a/c_A}
\sum_{i\in S}
\Tr\!\left(
N_y\rho_B^{(i)}
\right)
\nonumber\\
&=
\max_{|S|\leq a/c_A}
\Tr\!\left[
N_y
\left(
\sum_{i\in S}\rho_B^{(i)}
\right)
\right]
\nonumber\\
&\leq
\Tr(N_y)
\max_{|S|\leq a/c_A}
\left\|
\sum_{i\in S}
\rho_B^{(i)}
\right\|_{\rm op}.
\end{align}
Summing over $y$ and using $\sum_yN_y=I_B$, and hence $\sum_y\Tr N_y=b$, gives
\begin{equation}
P_{\rm succ}^{B\rightarrow A}
\lesssim
\frac{b}{r}
\max_{|S|\leq a/c_A}
\left\|
\sum_{i\in S}
\rho_B^{(i)}
\right\|_{\rm op}.
\label{eq:oneway-subset-bound}
\end{equation}
Thus it remains to bound the operator norm of the sum of any subset of at most $a/c_A$ of the random states $\rho_B^{(i)}$.

For any fixed subset $S$, project the virtual $R$ leg of the Haar-random tensor onto the subspace spanned by the basis states with labels $i\in S$.
After normalization, the resulting state is Haar random on $B\otimes C_B\otimes S$.
Up to the same subleading fluctuations in the slice norms discussed above, its reduced state on $B$ is
\begin{equation}
\frac{1}{|S|}
\sum_{i\in S}
\rho_B^{(i)}.
\end{equation}
The operator norm of this reduced state is the maximal bipartite product overlap across $B:(C_BS)$.
The bipartite specialization of the one-tensor maximal product-overlap bound of Ref.~\cite{MoriYoshidaREE}, with $C_BS$ regarded as a single subsystem of dimension $|S|c_B$, therefore gives
\begin{equation}
\left\|
\frac{1}{|S|}
\sum_{i\in S}
\rho_B^{(i)}
\right\|_{\rm op}
\lesssim
\frac{1}{b}
+
\frac{1}{|S|c_B}.
\end{equation}
Equivalently,
\begin{equation}
\left\|
\sum_{i\in S}
\rho_B^{(i)}
\right\|_{\rm op}
\lesssim
\frac{1}{c_B}
+
\frac{|S|}{b}.
\label{eq:oneway-fixed-subset-bound}
\end{equation}

The bound of Ref.~\cite{MoriYoshidaREE} holds with a failure probability exponentially small in $b+|S|c_B$.
For a fixed value of $|S|$, the number of possible subsets is at most $r^{|S|}$.
Since $\log r=O(n)$ while $c_B=2^{\Omega(n)}$, the union-bound cost $|S|\log r$ is parametrically smaller than the probability exponent $|S|c_B$.
A further union bound over the possible values $1\leq |S|\leq a/c_A$ therefore does not modify the leading estimate.
Consequently,
\begin{equation}
\max_{|S|\leq a/c_A}
\left\|
\sum_{i\in S}
\rho_B^{(i)}
\right\|_{\rm op}
\lesssim
\frac{1}{c_B}
+
\frac{a}{bc_A}.
\label{eq:oneway-random-subspace-bound}
\end{equation}
Combining Eqs.~\eqref{eq:oneway-subset-bound} and \eqref{eq:oneway-random-subspace-bound} proves Eq.~\eqref{eq:oneway-final-bound}.

Using the local triangle inequalities with extensive gaps,
\begin{equation}
R+C_A-A=\Omega(n),
\qquad
R+C_B-B=\Omega(n),
\end{equation}
we have
\begin{equation}
\frac{a}{rc_A}
=
2^{-(R+C_A-A)},
\qquad
\frac{b}{rc_B}
=
2^{-(R+C_B-B)}.
\end{equation}
Equation~\eqref{eq:oneway-final-bound} therefore implies
\begin{equation}
P_{\rm succ}^{B\rightarrow A}
=
2^{-\Omega(n)}.
\end{equation}
Exchanging $A$ and $B$ gives similarly
\begin{equation}
P_{\rm succ}^{A\rightarrow B}
=
2^{-\Omega(n)}.
\end{equation}

This should be contrasted with the separable measurement constructed in the main text, for which
\begin{equation}
P_{\rm succ}^{\rm SEP}
=
1-o(1).
\end{equation}
Thus the two-tensor ensemble exhibits an asymptotic separation between separable measurements and one-way LOCC in either direction.

\section{Bipartite dephasing and the entropy criterion}
\label{app:bipartite-dephasing}

The basic idea is to divide the complementary boundary region $C$ into two parts, $C_A$ and $C_B$, and consider a boundary bipartition $AC_A:BC_B$.
Let $\Gamma'$ be a bulk bipartition surface dividing the tensor network into two regions $V_A'$ and $V_B'$ homologous to $AC_A$ and $BC_B$, respectively.
We place a GHZ membrane along $\Gamma'$, which amounts to dephasing the virtual bonds across this bipartition surface, leading to a separable state across $AC_A:BC_B$,
\begin{equation}
\sigma^{\Gamma'}_{AC_A BC_B}
=
\sum_i p_i
|\psi_i\rangle\langle\psi_i|_{AC_A}
\otimes
|\phi_i\rangle\langle\phi_i|_{BC_B},
\end{equation}
where $i$ denotes the collection of virtual-bond labels on $\Gamma'$.
Since we have access only to $A$ and $B$, not all the virtual-bond labels on $\Gamma'$ can necessarily be resolved.
Here we ask which portion of $\Gamma'$ can be resolved by a separable measurement on $AB$ and how much bulk information becomes reconstructable as a result.

To identify the reconstructable bulk region after bipartite dephasing along $\Gamma'$, we compute the second R\'enyi entropy of the reduced state $\sigma^{\Gamma'}_{AB}$.
In the Ising--OR model, we set the boundary spins to one on $A$ and $B$ and to zero on $C_A$ and $C_B$.
In the dominant replica configuration, a domain wall separates the bulk region adjacent to $AB$ from that adjacent to $C$.
We denote the bulk region with replica spin one by $M$.
The replica domain wall, together with the portion of $\Gamma'$ inside $M$, forms a tripartition surface $\Gamma_M$.
By construction, the area of $\Gamma_M$ is equal to the minimum of the Ising--OR action for $\Gamma'$,
\begin{equation}
T_{AB}(\Gamma')=\operatorname{Area}(\Gamma_M).
\end{equation}

We will show that the tripartition surface $\Gamma_M$ obtained in this manner automatically satisfies the entropy criterion for separable reconstruction,
\begin{equation}
T_{AB}(\Gamma_M)=\operatorname{Area}(\Gamma_M).
\label{eq:bipartite-induced-criterion}
\end{equation}
Thus, resolving the virtual-bond labels on $\Gamma_M$ allows us to reconstruct the bulk region $M$ by separable operations on $AB$.

Different choices of the bipartition surface $\Gamma'$ give rise to different tripartition surfaces and hence different reconstructable regions.
Conversely, for any tripartition surface $\Gamma$ satisfying the entropy criterion, one can find a bipartition surface $\Gamma'$ such that the corresponding region $M(\Gamma')$ contains $V_A(\Gamma)\cup V_B(\Gamma)$.
Combining these two observations, we obtain an alternative characterization of the SEP reconstruction region,
\begin{equation}
\mathcal R_{\rm SEP}(A:B)
=
\bigcup_{\Gamma'}M(\Gamma'),
\label{eq:bipartite-sep-region}
\end{equation}
where the union is taken over all bipartition surfaces associated with the boundary bipartition $AC_A:BC_B$.

\begin{figure}[t]
  \centering
  \begin{minipage}[t]{0.35\textwidth}
    a) adjacent $AB$\\[2pt]
    \includegraphics[width=\linewidth]{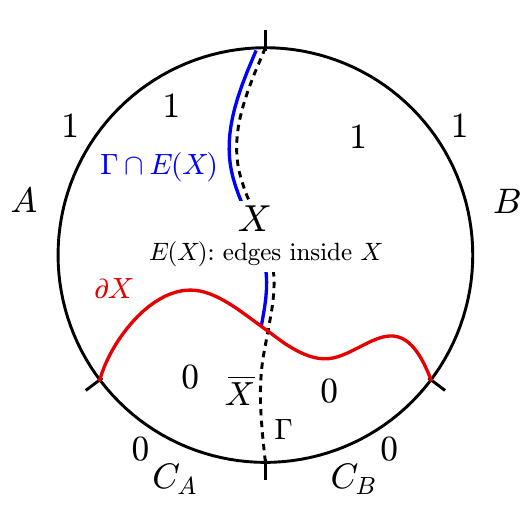}
  \end{minipage}%
  \hspace{0.15\textwidth}
  \begin{minipage}[t]{0.35\textwidth}
    b) disjoint $AB$\\[10pt]
    \includegraphics[width=\linewidth]{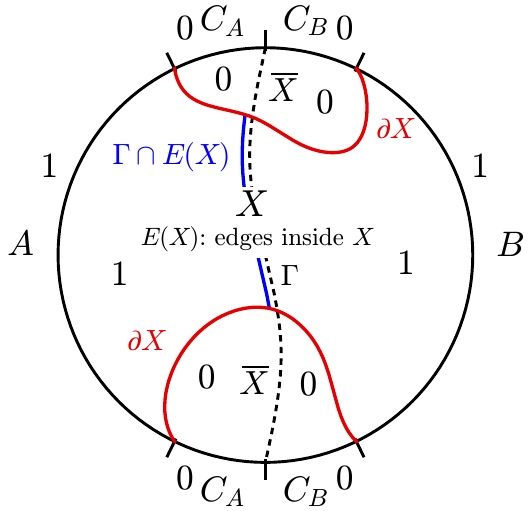}
  \end{minipage}
  \caption{An arbitrary spin-one and spin-zero region $X,\overline{X}$ for a) adjacent and b) disjoint boundary regions $A$ and $B$. The domain wall $\partial X$ is shown in red, the surface $\Gamma$ is indicated by the dotted lines, and the dephased edges inside $X$, $\Gamma\cap E(X)$, are shown in blue. 0 and 1 denote the replica spins.}
  \label{fig:ising-or-region}
\end{figure}

We show these two results below.
We consider a finite tensor network with vertex set $V$.
Throughout this appendix, the boundary conditions on the replica spins are fixed to one on $A$ and $B$ and to zero on $C$.
For a set of dephased bonds along $\Gamma$,\footnote{We also use $\Gamma$ to denote the set of the dephased edges.} we denote the Ising--OR action by $F_\Gamma [X]$, where $X\subseteq V$ and $\overline{X}=V\setminus X$ are the regions with replica spin one and zero, respectively.
Let $\partial X$ denote the set of edges across the domain wall between $X$ and $\overline{X}$, and let $E(X)$ denote the set of edges inside $X$. 
These definitions are illustrated in Fig.~\ref{fig:ising-or-region} for adjacent and disjoint boundary regions $A$ and $B$, with $\Gamma$ taken to be a bipartition surface for concreteness.

The Ising--OR action can then be written as
\begin{equation}
F_\Gamma [X]
=
\operatorname{Area}(\partial X)
+
\operatorname{Area}(\Gamma\cap E(X)).
\label{eq:ising-or-region-action}
\end{equation}
The first term accounts for the contributions from the replica domain wall, while the second term accounts for the additional OR contributions from dephased bonds inside the spin-one region.

\paragraph{Entropy criterion for the induced tripartition surface.}

Let $M$ be a minimizing spin-one region for the Ising--OR action associated with $\Gamma'$.
The induced tripartition consists of the three regions
\begin{equation}
V_A=M\cap V_A',
\qquad
V_B=M\cap V_B',
\qquad
V_C=V\setminus M.
\end{equation}
The corresponding tripartition surface is
\begin{equation}
\Gamma_M=\partial M\cup\bigl(\Gamma'\cap E(M)\bigr).
\end{equation}
By Eq.~\eqref{eq:ising-or-region-action}, we have
\begin{equation}
F_{\Gamma'}[M]=\operatorname{Area}(\Gamma_M).
\end{equation}

We now consider the Ising--OR action associated with $\Gamma_M$.
For any replica configuration, setting all the spins outside $M$ to zero cannot increase the action.
Indeed, the contributions from edges entirely outside $M$ become zero, while the OR contributions from edges on $\partial M$ cannot increase.
It follows that
\begin{equation}
F_{\Gamma_M}[X]\geq F_{\Gamma_M}[X\cap M].
\end{equation}
For replica configurations whose spin-one regions are contained in $M$, the actions associated with $\Gamma_M$ and $\Gamma'$ are identical.
This is because the two membranes coincide inside $M$, while along $\partial M$ the Ising and OR interactions give the same contribution when the spin outside $M$ is zero.
Since $M$ is a minimizing spin-one region for $\Gamma'$, we obtain
\begin{align}
F_{\Gamma_M}[X]
&\geq F_{\Gamma_M}[X\cap M]
\\
&=F_{\Gamma'}[X\cap M]
\\
&\geq F_{\Gamma'}[M]
\\
&=\operatorname{Area}(\Gamma_M).
\end{align}
The lower bound is attained by choosing $X=M$.
Consequently,
\begin{equation}
T_{AB}(\Gamma_M)=\operatorname{Area}(\Gamma_M),
\end{equation}
which shows Eq.~\eqref{eq:bipartite-induced-criterion}.

\paragraph{Characterization of the SEP reconstruction region.}

To show Eq.~\eqref{eq:bipartite-sep-region}, we first note that the Ising--OR action is submodular,
\begin{equation}
F_\Gamma [X\cup Y]+F_\Gamma [X\cap Y]
\leq
F_\Gamma [X]+F_\Gamma [Y].
\label{eq:ising-or-submodularity}
\end{equation}
This follows from the submodularity of the ordinary Ising interaction $|s_u-s_v|$ and the OR interaction $\max\{s_u,s_v\}$.
Since both the union and intersection preserve the boundary conditions, the union of two minimizing spin-one regions is again a minimizer.
Thus, for each bipartition surface $\Gamma'$, there exists a unique largest minimizing spin-one region with respect to inclusion, which we denote by $M(\Gamma')$.

The result shown above implies that
\begin{equation}
\bigcup_{\Gamma'}M(\Gamma')
\subseteq
\mathcal R_{\rm SEP}(A:B).
\end{equation}

To show the converse inclusion, consider an arbitrary tripartition surface $\Gamma$ satisfying the entropy criterion, and denote its reconstructable region by
\begin{equation}
U=V_A(\Gamma)\cup V_B(\Gamma).
\end{equation}
We extend the $A:B$ interface of $\Gamma$ through the remaining region $V_C(\Gamma)$ to obtain a bipartition surface $\Gamma'$ associated with the prescribed boundary bipartition $AC_A:BC_B$.
By construction, $\Gamma'$ and $\Gamma$ coincide inside $U$.
For any allowed spin-one region $X\subseteq U$, the Ising--OR actions associated with $\Gamma'$ and $\Gamma$ are therefore identical.
Since $\Gamma$ satisfies the entropy criterion, we have
\begin{equation}
F_{\Gamma'}[X]
=
F_\Gamma[X]
\geq
F_\Gamma[U]
=
F_{\Gamma'}[U].
\end{equation}

Let $M=M(\Gamma')$ be the largest minimizing spin-one region for $\Gamma'$.
Applying Eq.~\eqref{eq:ising-or-submodularity} to $M$ and $U$, we obtain
\begin{align}
F_{\Gamma'}[M\cup U]-F_{\Gamma'}[M]
&\leq
F_{\Gamma'}[U]-F_{\Gamma'}[M\cap U]
\\
&\leq 0,
\end{align}
where the last inequality follows from the preceding equation.
Since $M$ is already a minimizer, $M\cup U$ must also be a minimizer.
Furthermore, since $M$ is the largest minimizing spin-one region, we conclude that
\begin{equation}
U\subseteq M(\Gamma').
\end{equation}
Thus every reconstructable region associated with an entropy-saturating tripartition surface is contained in a region obtained by bipartite dephasing.
Combining the two inclusions shows
\begin{equation}
\mathcal R_{\rm SEP}(A:B)
=
\bigcup_{\Gamma'}M(\Gamma').
\end{equation}

\section{Details of reconstruction regions in vacuum AdS$_3$}
\label{app:AdS3-reconstruction}

In this appendix, we collect the calculations used in Sec.~\ref{sec:vacuum-AdS3}.
We work on the upper-half-plane representation of a static slice of vacuum AdS$_3$,
\begin{equation}
ds^2
=
L^2\frac{dx^2+dz^2}{z^2},
\end{equation}
where $L$ is the AdS radius.

\subsection{Three neighboring boundary regions}
\label{app:three-neighboring-regions}

We place the three boundary junctions at
\begin{equation}
x=-1,
\qquad
x=1,
\qquad
x=\infty,
\end{equation}
corresponding to the $BC$, $CA$, and $AB$ junctions, respectively.
A geodesic tripartition surface is specified by its bulk tri-junction
\begin{equation}
P=(x,z).
\end{equation}
The $AB$ segment is the vertical geodesic extending from $P$ to infinity, while the other two segments are the geodesics joining $P$ to $-1$ and $1$.

Up to a cutoff-dependent constant independent of $P$, the total regulated length is
\begin{equation}
\mathcal A(x,z)
=
L\log
\left[
\frac{
\bigl((x-1)^2+z^2\bigr)
\bigl((x+1)^2+z^2\bigr)
}{
z^3
}
\right].
\label{eq:app-ABC-area}
\end{equation}
Its global minimum occurs at
\begin{equation}
P_*=(0,\sqrt{3}),
\end{equation}
which gives the minimal tripartition surface.

\begin{figure}[t]
\centering
\includegraphics[width=0.55\textwidth]{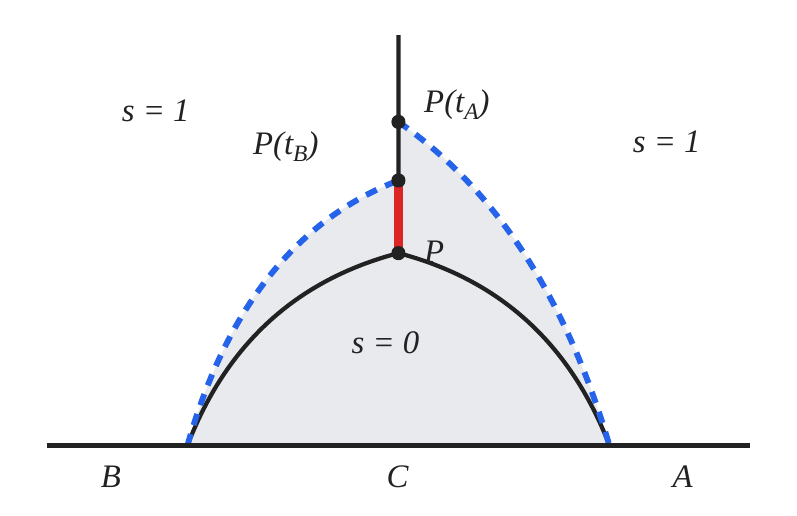}
\caption{
Competing replica configuration for a fixed GHZ membrane with tri-junction $P$.
The solid black lines denote the original GHZ membrane, while the dashed blue lines denote the new replica domain walls.
The enlarged $s=0$ region meets the two sides of $\Gamma_{AB}$ at $P(t_A)$ and $P(t_B)$, respectively.
The red segment denotes the portion of $\Gamma_{AB}$ on which both adjacent spins become zero and hence the OR interaction vanishes.
}
\label{fig:app-ABC-deltaF}
\end{figure}

We next derive the reconstruction criterion for a general junction $P$.
Parameterize the $AB$ geodesic by
\begin{equation}
P(t)
=
(x,ze^t),
\qquad
t\geq0,
\end{equation}
where the hyperbolic distance from the original junction is $Lt$.
We consider a competing replica configuration obtained by enlarging the $s=0$ region into the regions originally assigned to $A$ and $B$.
The enlarged $s=0$ region may meet the two sides of $\Gamma_{AB}$ at different positions $P(t_A)$ and $P(t_B)$, as illustrated in Fig.~\ref{fig:app-ABC-deltaF}.
After replacing the new $AC$ and $BC$ interfaces by geodesics, the change in the Ising--OR action is
\begin{equation}
\Delta F(t_A,t_B)
=
f_+(t_A)-f_+(0)
+
f_-(t_B)-f_-(0)
-
L\min\{t_A,t_B\},
\label{eq:app-ABC-deltaF}
\end{equation}
where
\begin{equation}
f_\pm(t)
=
L\log
\left[
\frac{
(x\mp1)^2+z^2e^{2t}
}{
ze^t
}
\right].
\end{equation}
The last term in Eq.~\eqref{eq:app-ABC-deltaF} is the length of the original $\Gamma_{AB}$ segment that no longer contributes to the OR interaction.

Since the functions $f_\pm(t)$ and $-\min\{t_A,t_B\}$ are convex, $\Delta F(t_A,t_B)$ is convex.
It therefore suffices to examine the allowed infinitesimal deformations at $t_A=t_B=0$.
The original junction minimizes the action when
\begin{equation}
f_+'(0)\geq0,
\qquad
f_-'(0)\geq0,
\qquad
f_+'(0)+f_-'(0)\geq L.
\label{eq:app-ABC-derivative-condition}
\end{equation}
Using
\begin{equation}
\frac{f_\pm'(0)}{L}
=
\frac{
z^2-(x\mp1)^2
}{
z^2+(x\mp1)^2
},
\end{equation}
these conditions reduce to
\begin{equation}
z^4
-
2(1+x^2)z^2
-
3(1-x^2)^2
\geq0.
\end{equation}
Equivalently,
\begin{equation}
z^2
\geq
z_*^2(x)
:=
1+x^2
+
2\sqrt{x^4-x^2+1}.
\label{eq:app-ABC-hstar}
\end{equation}
This reproduces Eq.~\eqref{eq:ABC-SEP-condition}.

For $x=0$, Eq.~\eqref{eq:app-ABC-hstar} gives $z\geq\sqrt{3}$, so a reflection-symmetric membrane cannot extend the reconstructable region beyond that of $\Gamma_{\min}$.
The enlargement instead arises by sweeping over asymmetric admissible membranes.

The boundary of the full SEP reconstruction region is obtained from the envelope of the geodesic legs associated with the saturated family $z=z_*(x)$.
The envelope is formed by two circular arcs,
\begin{align}
(x-c_*)^2+z^2
&=
(1+c_*)^2,
\qquad
-1\leq x\leq0,
\\
(x+c_*)^2+z^2
&=
(1+c_*)^2,
\qquad
0\leq x\leq1,
\end{align}
where
\begin{equation}
c_*
=
-2-\sqrt{2}+\sqrt{3}+\sqrt{6}
\simeq
0.76733.
\end{equation}
In particular, the SEP boundary intersects the symmetry axis at
\begin{equation}
z_{\rm SEP}
=
\sqrt{1+2c_*}
\simeq
1.59206,
\end{equation}
which lies below the minimal-tripartition junction,
\begin{equation}
z_{\rm SEP}
<
\sqrt{3}
\simeq
1.73205.
\end{equation}
This explicitly shows that sweeping over the admissible GHZ membranes enlarges the reconstruction region beyond $V_{AB}^{\min}$.

\subsection{Reflection-symmetric separated regions}
\label{app:separated-regions}

We place the four boundary junctions at
\begin{equation}
-1,
\qquad
-\kappa,
\qquad
\kappa,
\qquad
1,
\end{equation}
with
\begin{equation}
A=(-1,-\kappa),
\qquad
C_A=(-\kappa,\kappa),
\qquad
B=(\kappa,1),
\end{equation}
and $C_B$ the complementary interval through infinity.

The three geometric transitions discussed in Sec.~\ref{subsec:separated-regions} have been analyzed previously~\cite{MoriYoshidaConnectedWedge,GaddeKrishnaSharma2023,Anegawa:2025prn,MoriYoshidaREETripartite}.
In our parametrization, the connected-entanglement-wedge transition occurs at
\begin{equation}
\kappa_{\rm conn}
=
3-2\sqrt{2}
\simeq
0.171573.
\end{equation}
The minimal tripartition surface changes from the disconnected configuration $\gamma_A\cup\gamma_B$ to the connected two-junction configuration at
\begin{equation}
(1-\kappa_\Gamma)^4
=
\frac{256\kappa_\Gamma}{27},
\qquad
\kappa_\Gamma
\simeq
0.0766602,
\end{equation}
while the nontrivial entanglement-wedge cross section appears at~\cite{MoriYoshidaConnectedWedge}
\begin{equation}
(1-\kappa_{\rm EW})^4
=
16\kappa_{\rm EW}(1+\kappa_{\rm EW})^2,
\qquad
\kappa_{\rm EW}
\simeq
0.0470219.
\end{equation}
Thus
\begin{equation}
\kappa_{\rm EW}
<
\kappa_\Gamma
<
\kappa_{\rm conn}.
\end{equation}

For later comparison, we only record the geometric data relevant to the reconstruction regions.
In the connected tripartition phase, the two tri-junctions of $\Gamma_{\min}$ are
\begin{equation}
P_-=(0,\sqrt{3}\,\kappa),
\qquad
P_+
=
\left(
0,
\frac{1}{\sqrt{3}}
\right).
\label{eq:app-separated-min-junctions}
\end{equation}
For $\kappa<\kappa_{\rm EW}$, the nontrivial $EW(A:C)$ intersects the symmetry axis at
\begin{equation}
z_{\rm EW,-}
=
\kappa
\sqrt{
\frac{3+\kappa}{1+3\kappa}
},
\qquad
z_{\rm EW,+}
=
\sqrt{
\frac{1+3\kappa}{3+\kappa}
}.
\label{eq:app-separated-EW-axis}
\end{equation}
The corresponding $EW(B:C)$ is obtained by reflection.
Comparing Eqs.~\eqref{eq:app-separated-min-junctions} and \eqref{eq:app-separated-EW-axis}, one finds
\begin{equation}
z_{\rm EW,-}
<
\sqrt{3}\,\kappa,
\qquad
z_{\rm EW,+}
>
\frac{1}{\sqrt{3}}.
\end{equation}
Thus the one-way-LOCC reconstruction regions extend beyond $V_{AB}^{\min}$ for $\kappa<\kappa_{\rm EW}$.

\paragraph{Reconstruction criterion for two-junction membranes.}

Consider two junctions
\begin{equation}
P_-=(x_0,z_-),
\qquad
P_+=(x_0,z_+),
\end{equation}
connected by a vertical $\Gamma_{AB}$ segment, with the lower junction connected to $\pm\kappa$ and the upper junction to $\pm1$.
We consider the family with $|x_0|<\kappa$ and $0<z_-<z_+$.
Applying the tri-junction stability conditions derived in the preceding subsection to the two junctions, we obtain
\begin{equation}
z_-
\geq
z_-^*(x_0),
\qquad
z_+
\leq
z_+^*(x_0),
\end{equation}
where
\begin{equation}
\bigl(z_-^*(x_0)\bigr)^2
=
\kappa^2+x_0^2
+
2\sqrt{
x_0^4-\kappa^2x_0^2+\kappa^4
},
\label{eq:app-hminus-star}
\end{equation}
and
\begin{equation}
\bigl(z_+^*(x_0)\bigr)^2
=
\frac{
2\sqrt{x_0^4-x_0^2+1}
-
1-x_0^2
}{3}.
\label{eq:app-hplus-star}
\end{equation}
The connected membrane must also satisfy $\mathcal L(\Gamma)\leq\mathcal L_{\rm disc}$, where the length of the disconnected competitor is
\begin{equation}
\mathcal L_{\rm disc}
=
L\log
\frac{(1-\kappa)^4}{\epsilon^4}
+
o(1).
\label{eq:app-Ldisc}
\end{equation}

For this family of membranes, the two tri-junction stability conditions and the comparison with the disconnected competitor are sufficient for the entropy criterion.
To see this, we may restrict the spin-one region to $V_A\cup V_B$, since setting the spins outside this region to zero cannot increase the Ising--OR action.
Closed domain walls can be removed, and a domain wall connecting two points on $\Gamma_{AB}$ can be removed by changing the spin trace along the intervening segment, since its length is at least the length of that segment and the OR cost can increase by at most the latter length.
After these cancellations, on each side of $\Gamma_{AB}$ there is either a direct domain wall joining the two boundary anchors or two domain walls ending on $\Gamma_{AB}$, with a single spin-one interval between them.
If the two spin-one intervals overlap, the change in the action is bounded from below by the two tri-junction stability conditions.
If the intervals are disjoint or one is absent, the action is bounded from below by $\mathcal L_{\rm disc}$, since each side then pays at least the length of the RT geodesic between its boundary anchors.
Hence the aligned replica configuration minimizes the action whenever the above conditions are satisfied.

\paragraph{A resolvable membrane beyond the minimal tripartition.}

We show that the SEP reconstruction region extends beyond $V_{AB}^{\min}$ throughout the connected minimal-tripartition phase, $0<\kappa<\kappa_\Gamma$.
Consider a small asymmetric deformation of the minimal tripartition surface given by
\begin{equation}
x_0=\alpha\kappa,
\qquad
z_-^2=(3+\alpha^2)\kappa^2,
\qquad
z_+^2=\frac13-\alpha^2\kappa^2,
\end{equation}
where $\alpha>0$ is sufficiently small.
Substituting these expressions into Eqs.~\eqref{eq:app-hminus-star} and \eqref{eq:app-hplus-star}, we find that both tri-junction stability conditions are satisfied.
Moreover, since the connected minimal tripartition has strictly smaller area than the disconnected competitor for $\kappa<\kappa_\Gamma$, the same holds for sufficiently small $\alpha$ by continuity.
The deformed membrane therefore satisfies the reconstruction criterion.

The lower interface adjacent to $A$ is a semicircle with center
\begin{equation}
c_\alpha
=
\kappa\frac{1+\alpha^2}{1+\alpha}
\end{equation}
and radius $c_\alpha+\kappa$.
For the minimal tripartition surface, the corresponding center is $c_0=\kappa$.
Since $c_\alpha<\kappa$ for $0<\alpha<1$, the deformed interface lies below the minimal interface at $x=-\kappa/2$.
For sufficiently small $\alpha$, the upper interface remains above both lower interfaces at this point, so the deformed membrane reconstructs an open region outside $V_{AB}^{\min}$.
Hence,
\begin{equation}
V_{AB}^{\min}
\subsetneq
\mathcal R_{\rm SEP}(A:B)
\end{equation}
throughout $0<\kappa<\kappa_\Gamma$.

\paragraph{A resolvable membrane beyond one-way LOCC.}

Consider the explicit choice
\begin{equation}
x_0=\frac{\kappa}{2},
\qquad
z_-=\frac{\sqrt{13}}{2}\kappa,
\qquad
z_+=\frac12.
\label{eq:app-separated-explicit-membrane}
\end{equation}
For the lower junction,
\begin{equation}
\bigl(z_-^*(\kappa/2)\bigr)^2
=
\frac{5+2\sqrt{13}}{4}\kappa^2
<
\frac{13}{4}\kappa^2
=
z_-^2,
\end{equation}
and the upper-junction condition is also satisfied throughout $0<\kappa<\kappa_{\rm EW}$.
The regulated length of this membrane is
\begin{equation}
\mathcal L(\Gamma)
=
L\log
\left[
\frac{
77\kappa
\left(
25-6\kappa^2+\kappa^4
\right)
}{
52\sqrt{13}\,\epsilon^4
}
\right]
+
o(1),
\label{eq:app-separated-explicit-length}
\end{equation}
which is smaller than Eq.~\eqref{eq:app-Ldisc} throughout $0<\kappa<\kappa_{\rm EW}$.
The membrane therefore satisfies the reconstruction criterion.

It remains to compare the resulting reconstruction region with the one-way-LOCC region.
The lower interface adjacent to $A$ lies on
\begin{equation}
\left(
x-\frac{5\kappa}{6}
\right)^2+z^2
=
\left(
\frac{11\kappa}{6}
\right)^2.
\end{equation}
At $x=-\kappa/2$, its height is
\begin{equation}
z_\Gamma^2
=
\frac{19}{12}\kappa^2,
\end{equation}
whereas the boundary of $K(A:C)\cup K(B:C)$ has
\begin{equation}
z_K^2
=
\kappa^2
\left(
\frac34
+
\frac{1-\kappa}{1+3\kappa}
\right).
\end{equation}
Their difference is
\begin{equation}
z_K^2-z_\Gamma^2
=
\kappa^2
\frac{
1-21\kappa
}{
6(1+3\kappa)
}.
\end{equation}
Since
\begin{equation}
\kappa_{\rm EW}
\simeq
0.0470219
<
\frac{1}{21},
\end{equation}
this difference is positive throughout $0<\kappa<\kappa_{\rm EW}$.
The asymmetric membrane therefore reaches strictly beyond the one-way-LOCC reconstruction region.

\subsection{Disconnected minimal tripartition}
\label{app:disconnected-tripartition}

As we have seen in the examples of vacuum AdS, the SEP reconstruction region can extend beyond the bulk regions associated with the minimal tripartition surface.
Here we ask whether such an enlargement is possible when the minimal tripartition surface is disconnected.
We will make a general observation that is not restricted to the geometry of vacuum AdS.

Suppose that the unique minimal tripartition surface is given by
\begin{equation}
\Gamma_0=\gamma_A\cup\gamma_B.
\end{equation}
Note that the joint entanglement wedge $\mathcal E_{AB}$ can still be connected in this regime.
We show that, nevertheless, the SEP reconstruction region determined by the GHZ-membrane criterion coincides with the union of the individual entanglement wedges,
\begin{equation}
\mathcal R_{\rm SEP}(A:B)
=
\mathcal E_A\cup\mathcal E_B.
\label{eq:sep-disconnected-tripartition}
\end{equation}

Let $V_A^0$, $V_B^0$, and $V_C^0$ be the bulk regions associated with $\Gamma_0$, and consider another tripartition surface $\Gamma$ satisfying the entropy criterion.
We construct two auxiliary tripartitions $\Gamma_-$ and $\Gamma_+$ by taking
\begin{align}
V_X^-&=V_X\cap V_X^0,
\\
V_X^+&=V_X^0\cup(V_X\cap V_C^0),
\end{align}
for $X=A,B$, with the remaining regions assigned to $C$.
In particular, $\Gamma_+$ retains any enlargement of the reconstructable region beyond the individual entanglement wedges.

Since $V_A^0$ and $V_B^0$ share no interface, a cut-and-paste argument gives
\begin{equation}
|\Gamma_-|+|\Gamma_+|
\leq
|\Gamma|+|\Gamma_0|,
\label{eq:disconnected-tripartition-area}
\end{equation}
where $|\Gamma|$ denotes the area of $\Gamma$.
Indeed, away from $\Gamma_0$, the construction can only remove interfaces of $\Gamma$.
An edge on $\Gamma_0$ can contribute to both $\Gamma_-$ and $\Gamma_+$ only if it also belongs to $\Gamma$.

Now consider a replica configuration with spin one inside $V_A^-\cup V_B^-$ and spin zero elsewhere.
Its Ising--OR action for the membrane $\Gamma$ is precisely $|\Gamma_-|$.
Since $\Gamma$ satisfies the entropy criterion, we have
\begin{equation}
|\Gamma|=T_{AB}(\Gamma)\leq|\Gamma_-|.
\end{equation}
Combining this with Eq.~\eqref{eq:disconnected-tripartition-area} gives
\begin{equation}
|\Gamma_+|\leq|\Gamma_0|.
\end{equation}
By the uniqueness of the minimal tripartition, $\Gamma_+$ must coincide with $\Gamma_0$.
Hence no admissible tripartition surface can enlarge the reconstructable region beyond $\mathcal E_A\cup\mathcal E_B$.
Since the minimal tripartition surface itself satisfies the entropy criterion, we obtain Eq.~\eqref{eq:sep-disconnected-tripartition}.

In particular, for the reflection-symmetric separated regions in vacuum AdS, the SEP reconstruction region coincides with the union of the individual entanglement wedges in the regime $\kappa_\Gamma<\kappa<\kappa_{\rm conn}$, despite the connectivity of the joint entanglement wedge.

\mciteSetMidEndSepPunct{}{\ifmciteBstWouldAddEndPunct.\else\fi}{\relax}
\bibliographystyle{JHEP}
\bibliography{ref.bib}
\end{document}